%% file: draft_v1-2.tex
\documentclass[11pt,a4paper]{article}
\usepackage{jheppub}
\usepackage{amsfonts}
\usepackage{amsmath,amssymb,amsthm,mathtools}
\usepackage{thmtools} 
\usepackage{thm-restate}
\usepackage{xcolor}
\usepackage{framed}
\definecolor{shadecolor}{rgb}{0.90,0.90,0.90} 
\usepackage{esint}
\usepackage{physics}
\usepackage{bbm}
\usepackage{graphicx}
\usepackage{svg}
\graphicspath{{./images}}
\usepackage{subcaption}
\usepackage{array}
\usepackage{tikz}
\usetikzlibrary{arrows.meta,decorations.markings}
\usetikzlibrary{arrows.meta, positioning}
\usepackage{url}
\usepackage{multirow}
\usepackage{tabularray}
\usepackage{adjustbox}
\usepackage{comment}
\usepackage{tabularx}
\usepackage{slashed}
\usepackage{booktabs}
\usepackage[normalem]{ulem}
\newcolumntype{Y}{>{\centering\arraybackslash}X}
\usepackage{makecell}

\newcommand{\eq}[1]{eq.~(\ref{#1})}

\newcommand{\bea}{\begin{eqnarray}}
\newcommand{\eea}{\end{eqnarray}}

\newcommand{\nn}{\nonumber}

\usepackage{hyperref}

\usepackage{hyperref}

\preprint{TIFR/TH/26-40}

\begin{document}

\title{Duality shapes Regge trajectories: Convexity and  Nevanlinna-Pick positivity}

\author[a]{Avik Banerjee,}
\author[b,c]{Debsubhra Chakraborty,}
\author[a]{Rick S. Gupta}
\author[a]{and Tejaswini Majumdar}

\affiliation[a]{Department of Theoretical Physics, Tata Institute of Fundamental Research, Homi Bhabha Road, Colaba, Mumbai 400005, India}
\affiliation[b]{Center for Theoretical Physics, Massachusetts Institute of Technology, Cambridge, MA 02139, USA}
\affiliation[c]{The NSF AI Institute for Artificial Intelligence and Fundamental Interactions}

\emailAdd{avik92kol@gmail.com}
\emailAdd{chakra17@mit.edu}
\emailAdd{rsgupta@theory.tifr.res.in}
\emailAdd{tejaswini.majumdar@tifr.res.in}

\date{\today}


\abstract{We use the principle of duality to constrain the spectrum of higher-spin theories with meromorphic, crossing-symmetric amplitudes. In such theories, this principle states that an infinite sum over resonances exchanged in one channel must reproduce the poles of the crossed channel.  We give duality a precise mathematical formulation by observing that taking  multiple derivatives of the amplitude with respect to a Mandelstam variable yields a general Dirichlet series. We show that the boundary of convergence of this series traces the leading Regge trajectory. Together with unitarity, duality puts strong constraints on the shape of the leading Regge trajectory requiring it to be monotonic and convex; these properties imply the following bound for the masses of three successive spins: $M_J<M_{J+h}\leq 2 M_{J}- M_{J-h}$, where $h=1$ for planar amplitudes and $h=2$ for fully crossing-symmetric amplitudes. The fact that the  general Dirichlet series yields an analytic function inside the region where it converges, naturally suggests  analytic particle trajectories.  Assuming further that these trajectories are not multi-sheeted,  we derive a family of shifted Nevanlinna--Pick inequalities that jointly constrain the leading and daughter trajectories. We apply  these bounds to the light-meson spectrum in QCD, and show that   observed meson masses can be inferred to within a few percent of their true values. All the postdictions are consistent with the quoted experimental uncertainties. We further predict narrow mass ranges for higher-spin mesons that are yet to be observed.}


\maketitle

\section{Introduction} 

Massive higher-spin particles exist in nature. Experimentally many such particles have been seen in hadronic physics. For gravitational scattering, arguments based on causality suggest that consistent weakly coupled extensions of Einstein's gravity must contain an infinite tower of massive higher-spin particles~\cite{Camanho:2014Causality,DuttaChowdhury:2019CRG,
CaronHuot:2022Einstein,CaronHuot:2022Graviton}.

It is, however, challenging to develop a consistent
mathematical description of interacting massive higher
spin particles, whether through a Lagrangian approach
or otherwise~\cite{VeloZwanziger:1969,RahmanTaronna:Primer,
Bellazzini:MassiveHigherSpins,AfkhamiJeddi:MassiveHS}. Arguably, the most successful approach to the study of these theories has been the
$S$-matrix bootstrap, which constrains scattering amplitudes
using fundamental principles such as unitarity, crossing-symmetry,  polynomial boundedness at high energies and the analytic properties
implied by causality. This program dates back to the 1960s
and 1970s, when the search for crossing-symmetric
amplitudes with Regge behaviour~\cite{Regge, Gribvbook,  Collins:1971Regge} led to the Veneziano and
Virasoro--Shapiro amplitudes~\cite{Analytic_S-matrix,ven,Virasoro,Shapiro,mandelstam}.
Much of the recent activity has focused on using   bootstrap
principles to constrain the Wilson coefficients of low-energy
effective field theories~\cite{Pham:1985cr,Pennington:1994kc,
Ananthanarayan:1994hf,Distler:2006if,Adams:2006sv,deRham:2017avq,
deRham:2017zjm,Bellazzini:2016xrt,Arkani-Hamed:2020blm,
Chiang:2021ziz,Huang:2020nqy,Bellazzini:2020cot,Tolley:2020gtv,
Caron-Huot:2020cmc,Sinha:2020win}. This approach has led to numerical bounds on meson
couplings in large-$N_c$ QCD~\cite{Albert:2022oes,
Fernandez:2022kzi,Albert:2023seb} and to an exploration
of whether such bounds can single out the open
superstring amplitude~\cite{Berman:2023jys,
Berman:2024wyt,Berman:2024eid}.\footnote{Carving out the allowed region in the space of
Wilson coefficients is a broader field of research with
applications also in particle phenomenology and
cosmology~\cite{Baumann:Signs,Bellazzini:2018paj,
Zhang:2018shp,Bi:2019phv,Melville:Sky,Remmen:2019cyz,Zhang:2020jyn,Fuks:2020ujk,
Yamashita:2020gtt,Remmen:2020uze,Bonnefoy:2020yee,
Li:2021lpe,Grall:WithoutBoosts,deRham:WhenMatterMatters,
Azatov:2021ygj,Li:2022rag,Ghosh:GluonicSMEFT,
Chen:2023bhu,Chala:2023xjy,Chakraborty:2024ciu,
Desai:PhotonGluon,Desai:SpinThreeHalves}.} A complementary line of work asks what additional
assumptions are required to fix the amplitudes
uniquely~\cite{Chiang:2023StringEFT,
Cheung:2024Bootstrap,Cheung:2025tbr,Wan:2026Veneziano,
Huang:2026Uniqueness} or to establish properties such
as the (asymptotic) linearity of the leading Regge
trajectory~\cite{Caron-Huot:2016icg,Gadde:2025Classical}.

In this work we consider 2$\to$2 meromorphic, crossing-symmetric amplitudes. The first class of amplitudes we consider are   meromorphic and $st$-symmetric   with no $u$-channel poles. An amplitude with these properties is 
known to describe flavour-ordered pion scattering in
large-$N_c$ QCD as well as colour-ordered open-string
scattering at tree level~\cite{ven}. We also consider fully crossing symmetric meromorphic amplitudes; the tree-level scattering of closed strings~\cite{Virasoro,Shapiro} is known to satisfy these properties.

Despite the extensive literature on the subject, there are not many known analytical constraints   on the mass  spectrum of these theories that arise  solely from the standard bootstrap principles. Some notable results were recently derived in Ref.~\cite{Berman1}
for the $st$-symmetric case and subsequently extended to
the $stu$-symmetric case in Ref.~\cite{Berman:2024owc}.
These results concern the leading spin states, i.e. the
lightest spin-$p$ particles for all integers
$p\geq\lceil\alpha\rceil$ in the $st$-symmetric case
and all even integers in the same range in the
$stu$-symmetric case. Here $\alpha$ is the exponent
in the polynomial bound
$\lim_{|s|\to\infty} A(s,t)/s^\alpha=0$
at fixed $t\leq0$, where the massless exchange contributions
have been subtracted, as discussed in Sec.~\ref{constraints}.
Let $M_p$ denote the mass of the lightest spin-$p$
particle and let $h=1$ ($h=2$) for the $st$-symmetric
($stu$-symmetric) case. The sequential spin constraint
(SSC) and the sequential mass constraint (SMC) read,
respectively,
\begin{equation}
    M_{p+h}>M_p, \qquad
    \frac{M_{p+h}}{M_p}\leq\frac{M_p}{M_{p-h}}\,.
    \label{eq:intro-sequential}
\end{equation}
These bounds were also  obtained by constraining the space of Wilson-coefficients of the low-energy effective theory.

In this work  we   constrain the spectrum of particles in such theories using the principle of duality, a corollary that emerges    from standard bootstrap assumptions.  The  idea of duality arises from the apparent paradox that  using dispersion relations, the above class of  amplitudes can be written as a sum over contributions from only a single channel, e.g. we have for the $st$-symmetric amplitude, 
\bea
    {\cal A}^{st}(s,t)=\sum_{n=1}^{\infty}
    \frac{R_n(t)}{m_n^2-s}.
    \label{st-unsubtracted}
\eea
 where this expression holds  for $t\leq 0$, $m_n^2>0$ are the squared masses of the exchanged particles, $-R_n(t)$ is the residue at each pole and we have assumed  $\lim_{|s| \to \infty} {\cal A}(s,t) = 0$; we consider the general case without these simplifying assumptions in the main text.  Crossing-symmetry, however, requires  that the analytic continuation of the above expression should generate $t$-channel poles at the same locations. This is only  possible if the above expression is  an infinite series in $t$ with arbitrarily large powers of $t$. As we shall soon discuss, this leads to the requirement of an infinite number of particles including particles of arbitrarily high spin.

Historically, this idea played a key role in the discovery of    the Veneziano and
Virasoro--Shapiro amplitudes~\cite{Analytic_S-matrix,ven,Virasoro,Shapiro,mandelstam}  and thus string theory,   the only known theory involving higher spin particles  that is known to be fully consistent; see however Ref.~\cite{Coon:1969,Cheung:2022mkw,Geiser:2022Generalized,Cheung:2023adk,bespoke}. The  mathematical implications of duality have, however,  not been studied in full generality. In other words while there are some known solutions,  we do not have a systematic understanding of   the general implications of this principle on the properties of higher spin theories.

\begin{figure}[t]
\centering
\includegraphics[width=0.9 \textwidth]{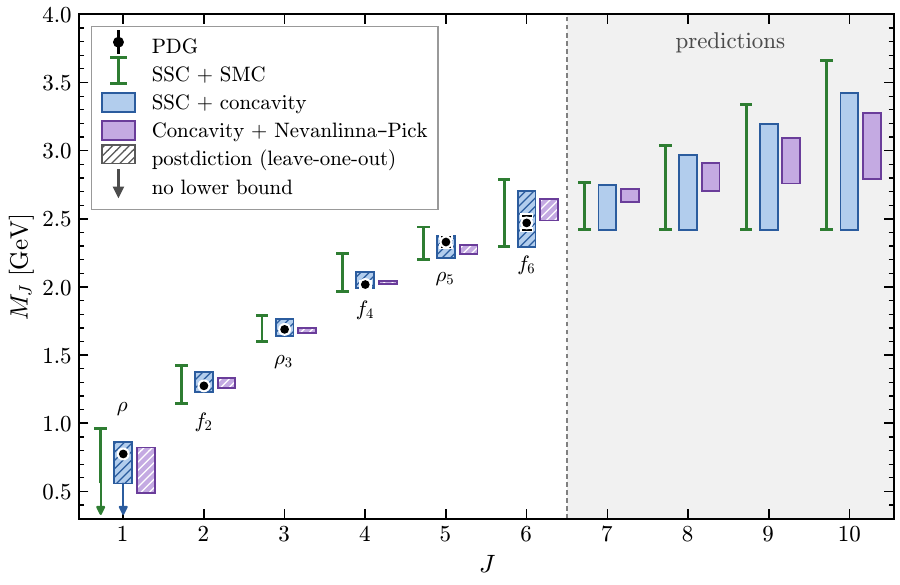}
\caption{Using the measured masses of any five of the six
observed mesons on the leading $\rho/f$ trajectory, we
postdict the mass of the remaining meson to within a few
percent. These postdictions (hatched purple regions) are
obtained by combining our bounds from concavity and Nevanlinna--Pick
positivity in \eq{eq:intro-concavity} and \eq{eq:intro-NP}. In all six cases, the postdicted
mass range overlaps with the experimental $1\sigma$
interval (points with error bars); see also Table~\ref{tab:meson-leading}. Using all six measured
masses as input, we also obtain stringent predictions for
the masses of the yet unobserved mesons with spin $J\geq 7$
(shaded purple region). For comparison, we show the weaker
bounds obtained by imposing the SSC and SMC (green) and
the SSC and concavity bound (blue). Arrows indicate the absence of a  lower bound. For details about the numerical procedure, see Sec.~\ref{sec:num}.} 
\label{fig:num-lead}
\end{figure}

We initiate a new approach to tackle this question in this and an upcoming work~\cite{longer}. Our main observation is that taking $p$ derivatives of the amplitude  with respect to $s$  gives a  general Dirichlet series with the coefficients, $R_n(t)$,\footnote{See also Ref.~\cite{Remmen:2026imb} where this observation was made in the context of the Veneziano amplitude but the connection to duality was not made.}
\begin{equation}
    \left.\frac{1}{p!}\frac{\partial^p A^{st}(s,t)}{\partial s^p}
    \right|_{s=0}
    =\sum_{n=1}^{\infty}\frac{R_n(t)}{(m_n^2)^{p+1}}\,,
    \label{eq:intro-dirichlet}
\end{equation}
We show that---as expected from duality---the $t$-channel poles in the crossed amplitude arise exactly when this series begins to diverge.  In fact,  we will show that, $J(t)$,  the abscissa of convergence of the series---i.e. the position of the vertical line in the complex-$p$ plane that defines the region of convergence of the series---is the same function as the leading Regge trajectory that tracks the spectrum of the leading spin states. 

The fact that $J(t)$ is determined by the residue functions
$R_n(t)$---each of which is a sum of Legendre polynomials
with non-negative coefficients---places powerful constraints
on its shape. As we shall show, two immediate consequences on  the shape of  $J(t)$ for positive $t$  are  \textit{monotonicity} and \textit{convexity}   when considered to be a function of $\sqrt{t}$. These in turn put constraints on the masses of the leading spin states and imply, respectively, the SSC and the following bound for the masses of the leading spin states,\footnote{As we will show later, the leading spin states lie on a curve, $M_0(p)$, that is the square root of the inverse of $J(t)$. This function is concave if $J(t)$ is convex with respect to $\sqrt{t}$. This is why we  call \eq{eq:intro-concavity} the \textit{concavity} bound.}
\begin{equation}
    {\rm \textbf{Concavity~bound}:}~~~~~~~~~~M_{p+h} \leq 2 M_p-M_{p-h}\,.
    \label{eq:intro-concavity}
\end{equation}

We then discuss how the analyticity of the general Dirichlet series for complex values of $p$  naturally suggests  that the $t$-channel poles should be promoted to  trajectories in the complex $p$ plane, $m_n^2 \to \mu_i(p)$,  that are given by analytic functions. Here  $M_0(p)= \sqrt{\mu_0(p)}$  is the trajectory corresponding to the leading spin states.  Using the fact that the general Dirichlet series must be analytic in its region of convergence, and making the additional assumption that  the $\mu_i(p)$ are single-sheeted, we   find a stringent requirement on the shape of the mass trajectories: 
\begin{equation}
    {\rm \textbf{~~~~Nevanlinna-Pick positivity}:}~~~~~~~~\left[\frac{M_{i,a}+M_{i,b}-2M_0(q)}{p_a+p_b-2q}\right]_{a,b=1}^n\succeq 0
    \label{eq:intro-NP}
 \end{equation}
where $M_{i,r}=\sqrt{\mu_i(p_r)}$ is the mass of the spin-$p_r$ particle on the   trajectory, $\mu_i(p)$.  The value of $q$ above is chosen such that $J(0)<q<\min_a p_a$. Notably this bound not only puts constraints on the leading trajectory but also the sub-leading ones.

These conditions can be used to put stringent constraints on the mass spectrum of the relevant theories. Assuming the large-$N_c$ approximation to hold to a good approximation in the real world, we    apply these constraints to the $\rho/f$ trajectory  in Fig.~\ref{fig:num-lead}. Fixing five of the six measured particles results in percent level postdictions for the mass of the remaining particle. We find remarkable agreement of our  postdiction and the measured central value which is always within the experimental error at 1$\sigma$ level, see  Table~\ref{tab:meson-leading}. A similar exercise for the sub-leading trajectory provides less precise ranges but is again in complete agreement with data, see Fig.~\ref{fig:meson-daughter}.

\section{Bootstrap constraints and setup}
\label{constraints}

 We  consider the 2$\to$2 scattering of  massless scalar particles in four spacetime dimensions. We now specify the theoretical requirements these amplitudes are required to satisfy for the rest of the analysis.

\subsection*{(I) Crossing Symmetry}

In this work we  consider two different cases: the $st$-symmetric amplitudes with no $u$-channel poles and  the $stu$-symmetric amplitude; we denote these by  ${\cal A}^{st}(s,t)$ and ${\cal A}^{stu}(s,t)$, respectively.
For the $st$-symmetric amplitude crossing symmetry can be expressed as the requirement,
\bea
{\cal A}^{st}(s,t)={\cal A}^{st}(t,s)
\eea
whereas for the $stu$-symmetric case we have, 
\bea
{\cal A}^{stu}(s,t)={\cal A}^{stu}(t,s)={\cal A}^{stu}(s,u),
\eea
with $u=-s-t$.

\subsection*{(II) Meromorphy, polynomial residues   and unitarity} 

We assume that the scattering amplitude is meromorphic with simple poles at the  squared masses  of the exchanged particles, i.e. for a fixed value of $t$, 
 \bea
 {\cal A}(s,t)\underset{s \to m_n^2}{\sim}\frac{-R_n(t)}{s-m_n^2}.
 \label{res}
\eea
Note that meromorphicity also implies that the sequence of poles $\{m_n^2\}$ has no finite accumulation point, that is $m_n^2\to\infty$ as $n\to\infty$. The residue at each pole can be written as sum over contributions of the   spins of the different particles being exchanged. For massive intermediate states this gives,
\bea
R_n(t)=-
    {\rm Res}_{s\to m_n^2} {\cal A}(s,t) \equiv  \sum_{j=0}^{j_n} g_{n,j}^2 m_n^2 P_j\left(1+\frac{2t}{m_n^2}\right)
    \label{res2}
\eea
where $g_{n,j}$ denotes dimensionless couplings  of the exchanged particles with the external scalar and the $P_j$ are the Legendre polynomials.  Unitarity implies that the squared couplings must be non-negative, i.e., 
\bea
g^2_{n,j}\geq0.
\label{unit}
\eea
In the $stu$-symmetric case, applying $tu$-crossing  to \eq{res}  implies that only even spins contribute to \eq{res2}.

We will assume that at a given mass-squared level, $m_n^2$,  only particles with spin up to a finite  value $j_n$ can be exchanged,  where $g^2_{n,j} >0$. Therefore $R_n(t)$ is a polynomial in $t$. The Legendre polynomial, $ P_j\left(1+{2t}/{m_n^2}\right)$, can be written as a polynomial in $t$ with only positive coefficients. Together with the non-negativity of $g^2_{n,j}$, this implies that,  $R_n(t)$ can also be written as a polynomial in $t$ with   positive coefficients. We will call $R_n(t)$ the residue function although technically it is the negative of the residue at $s=m_n^2$. For massless intermediate states we get a pole in the amplitude as $s\to0$,
\bea
 {\cal A}(s,t) \underset{s \to 0}{\sim}  -\sum_{j=0}^{J_0} \tilde{g}_{j}^2 \frac{t^j}{s}
 \label{mless}
\eea
where $J_0 \leq 2$, the maximum spin of the massless intermediate particles and $\tilde{g}_{j}$  is the coupling of  the massless spin-$j$ state with the external states.  If there are massless states we subtract the contribution due to their exchange as follows,
\bea
{A}(s,t)&=&{\cal A}(s,t)-{\cal A}_{\rm massless}(s,t)
\label{subtract}
\eea
to define the functions $A^{st}(s,t)$ and $A^{stu}(s,t)$ which are analytic at $s=t=0$. The  massless exchange contribution is itself crossing symmetric~\cite{Berman:2024owc}, i.e. $st$-symmetric for $st$ symmetric amplitudes and $stu$-symmetric for $stu$-symmetric amplitudes. The function obtained after removing  the massless contribution, ${A}^{st}(s,t)$ (${A}^{stu}(s,t)$), remains $st$-symmetric ($stu$-symmetric).

\subsection*{(III) Polynomial boundedness}
We assume that the amplitude is polynomially bounded,
i.e. there exists a real number $\alpha_0$ such that,
\begin{align}
    \lim_{\substack{|s|\to \infty \\ t<0}} \frac{{\cal A}(s,t)}{s^{\alpha_0}} = 0,
\end{align}
where   $t$ is held fixed. The amplitude, $A(s,t)$ with the massless pole contribution subtracted also satisfies polynomial boundedness,
\begin{align}
    \lim_{\substack{|s|\to \infty \\ t\leq0}} \frac{A(s,t)}{s^\alpha} = 0
    \label{pbound}
\end{align}
but in this case $\alpha= \max(\alpha_0, J_{0}+1)$ as  ${\cal A}_{\rm massless} \sim s^{J_0}$  for large $s$. Note that  having subtracted the massless pole we assume in \eq{pbound} that the amplitude $A(s,t)$ satisfies polynomial boundedness even at $t=0$. While our main results do not depend on the specific value of
$\alpha$, for definiteness we shall take $\alpha=2$~\cite{Berman:2024owc,Correia:2020Toolkit,Haring:2022cyf} in the
$st$-symmetric case---motivated also by the
Froissart--Martin bound for gapped theories~\cite{Froissart:1961,
Martin:1963,JinMartin:1964}---and take $\alpha=3$ in the
$stu$-symmetric case to allow for massless spin-two
exchange~\cite{Hong:2023ScalarTensor}.

\section{Duality} 
\label{sec:duality}
In this section we discuss the requirement of channel duality and find a precise mathematical expression for it.  We discuss   the $st$-symmetric and  $stu$-symmetric cases in separate subsections.
\subsection{Duality constraint for the $st$-symmetric case}

\begin{figure}[t!]
\centering
\definecolor{contourcyan}{RGB}{44, 173, 200}
\begin{tikzpicture}[
    scale=0.88,
    >=Stealth,
    axis/.style={black, line width=1.15pt},
    contour/.style={contourcyan, line width=1.15pt},
    smallContour/.style={contourcyan, line width=0.85pt},
    ccwOval/.style={
        contour,
        postaction={decorate},
        decoration={
            markings,
            mark=at position 0.19 with {\arrow[xshift=5pt]{Stealth[length=10.5pt, width=7.5pt]}}
        }
    },
    cwSmall/.style={
        smallContour,
        postaction={decorate},
        decoration={
            markings,
            mark=at position 0.125 with {\arrow[xshift=2.2pt]{Stealth[length=4.5pt, width=3.8pt]}}
        }
    },
    physPole/.style={fill=red, draw=red, circle, inner sep=1.5pt},
    mathPole/.style={fill=blue, draw=blue, circle, inner sep=1.5pt},
    axisDot/.style={fill=black, circle, inner sep=0.75pt}
]
    \def\smallR{0.30}

    \draw[axis, <->] (0, -3.85) -- (0, 4.15);
    \draw[axis, ->] (3.00, 0) -- (-7.35, 0);
    \draw[axis, ->] (6.00, 0) -- (7.35, 0);

    \node[anchor=east] at (-0.18, 3.88) {$\operatorname{Im}\mu$};
    \node[anchor=north] at (7.00, -0.22) {$\operatorname{Re}\mu$};
    \node[anchor=base] at (2.15, 3.78) {$\frac{A^{st}(\mu, t)}{\mu^2 (\mu-s)}$};
    \draw[axis] (6.15, 4.12) -- (6.15, 3.58) -- (6.75, 3.58);
    \node at (6.45, 3.86) {$\mu$};

    \draw[ccwOval] (0,0) ellipse [x radius=6.00, y radius=3.15];
    \node[anchor=south] at (-1.85, 3.22) {$C_\infty$};

    \node[mathPole] at (2.30, 1.75) {};
    \node[anchor=west, inner sep=4pt] at (2.30, 1.75) {$s$};

    \node[mathPole] at (0, 0) {};
    \draw[cwSmall] (0, 0) ++(90:\smallR) arc [start angle=90, delta angle=-360, radius=\smallR];
    \node[anchor=base west, inner sep=1.5pt] at (0.08, 0.56) {$C_0$};
    \node[anchor=base west, inner sep=1.5pt] at (0.08, -0.72) {\footnotesize $0$};

    \foreach \x/\lbl/\plbl in {
        1.60/C_1/m_1^2,
        3.00/C_2/m_2^2,
        4.50/C_n/m_n^2
    }{
        \node[physPole] at (\x, 0) {};
        \draw[cwSmall] (\x, 0) ++(90:\smallR) arc [start angle=90, delta angle=-360, radius=\smallR];
        \node[anchor=base] at (\x, 0.56) {$\lbl$};
        \node[anchor=base] at (\x, -0.72) {\footnotesize $\plbl$};
    }

    \foreach \x in {3.50, 3.75, 4.00, 5.02, 5.32, 5.62}{
        \node[axisDot] at (\x, 0) {};
    }

\end{tikzpicture}

\caption{The analytic structure of the integrand in \eq{integrand} in the complex-$\mu$ plane for fixed $t\leq0$. The poles in red are the poles of $A(\mu,t)$ at each $\mu=m_n^2$. The blue dots at $\mu=0, \mu=s$ are   additional poles of the integrand.}
\label{fig:main_contour}
\end{figure}
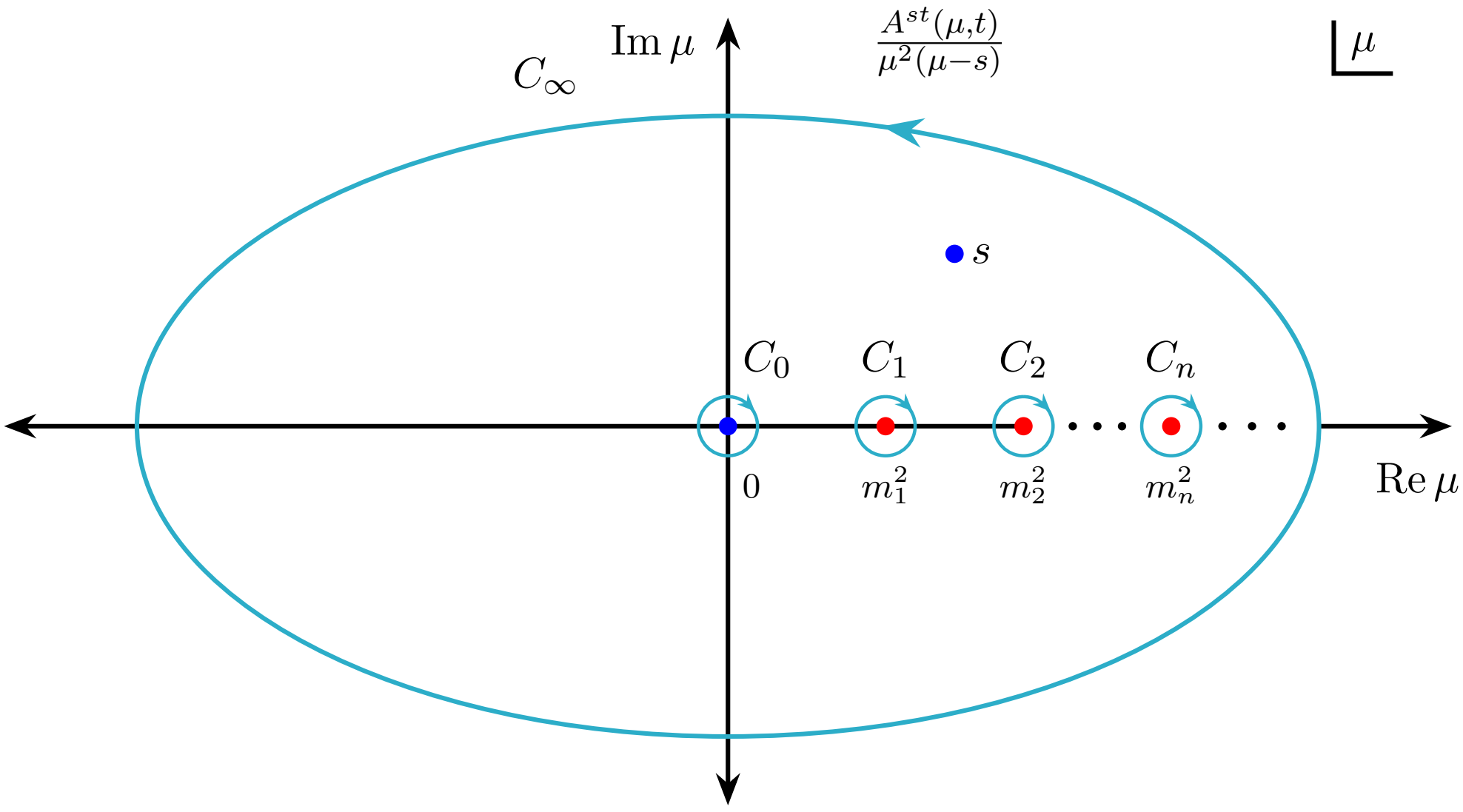

We   work with the pole subtracted amplitude, $A(s,t)$,   in \eq{subtract}.  Our starting point is the doubly subtracted dispersion relation for   $A(s,t)$, 
\bea
    A(s,t)&=& B_0(t)+  B_1(t) s  + \sum_{n}\left(\frac{R_n(t)}{m_n^2-s}-\frac{R_n(t)}{m_n^2}-\frac{R_n(t)s}{m_n^4}\right),
    \label{st}
\eea
which is valid for  $t \leq 0$. This can be derived by performing the contour integral,
\bea
\frac{1}{2\pi i} \oint_{\mathcal{C}}\frac{A(\mu,t)}{\mu^2(\mu-s)}d\mu \label{integrand}
\eea
over the contour, ${\cal C}=C_0+C_1+C_2 \cdots C_\infty$, shown in Fig.~\ref{fig:main_contour} and applying the polynomial bound in \eq{pbound} which allows us to neglect the contribution  at infinity. For definiteness we have taken $\alpha=2$ and therefore  performed two subtractions; it is straightforward to generalise the above expression for larger values of $\alpha$ by performing more subtractions.  The subtraction terms are analytic functions at $t=0$ because they can be written in terms of the pole subtracted amplitude, 
\bea
B_0(t)= A(0,t)\,, \qquad
B_1(t)= \frac{\partial A(s,t)}{\partial s}\Bigg |_{s\to 0},
\label{banalytic}
\eea
which is analytic at $s=t=0$.

An interesting  feature of \eq{st} is that the scattering amplitude has been expressed as a sum over $s$-channel exchanges only,  even though crossing symmetry mandates the existence of $t$-channel exchanges. As $A(s,t)=A(t,s)$, one can analogously express the amplitude just as a sum over only $t$-channel exchanges and subtraction terms,
\begin{align}
     A(t,s)= B_0(s)+  B_1(s) t  + \sum_{n}\left(\frac{R_n(s)}{m_n^2-t}-\frac{R_n(s)}{m_n^2}-\frac{R_n(s)t}{m_n^4}\right)\,,
    \label{ts}
\end{align}
which is valid for $s \leq 0$.  Suppose the spectrum contains a particle of spin $J\geq\alpha$, so that  the degree of some of of the residue functions in \eq{ts}, $R_n(s)$,  is at least $J\geq\alpha$.  In \eq{st} the highest power of $s$ in  the subtraction terms is, $s^{\lceil\alpha\rceil-1}<s^{J}$,  which implies that the subtraction terms cannot produce the $t$-channel pole for this particle with the correct residue. The poles at $t=m_n^2$ must, therefore, emerge from the sum over $s$-channel exchanges itself via analytic continuation.

This remarkable property, where a sum over exchanges in one
channel generates poles in the crossed channel via analytic continuation, is known as \emph{channel duality}~\cite{dhs1,dhs2}, or simply
\emph{duality}~\cite{ven,imachi,veneziano2,mandelstam}.
A direct consequence of duality is that the existence of
even a single particle of spin $J\geq \alpha$ requires an infinite
tower of particles with ever larger spin. This is because to obtain a $t$-channel pole from the sum on the right hand side  (RHS) of \eq{st}  we require infinitely large powers of $t$. Given our assumption of polynomial residues, the emergence of crossed-channel poles thus requires both infinitely many mass levels and arbitrarily high spins.

To obtain a mathematical expression for   duality we take $s$-derivatives on both sides of the equation $A(s,t)=A(t,s)$,
\bea
\frac{1}{p!}\frac{\partial^{p}}{\partial s^p} A(s,t)\bigg|_{s\to 0}=\frac{1}{p!} \frac{\partial^{p}}{\partial s^p} A(t,s)\bigg|_{s\to 0}
\label{duality0}
\eea
with $p \geq \lceil \alpha \rceil=2$. For the left and right hand sides above we respectively use the representation  in \eq{st} and \eq{ts}. Let us first  discuss the RHS   of \eq{duality0}. It is possible to take multiple derivatives of $A(t,s)$ as the functions, $B_0(s),\ B_1(s)$ and $R_n(s)$, are all analytic functions at $s=0$, see \eq{banalytic}. Thus we obtain, 
\bea
\frac{1}{p!}\frac{\partial^p}{\partial s^p} A(t,s)\bigg|_{s\to 0}= B_{0,p}+B_{1,p} t+ \sum_{n=n_p}^\infty r_{n,p}\left(\frac{1}{m_{n}^2-t}-\frac{1}{m_{n}^2}- \frac{t}{m_{n}^4}\right)
\label{rhs}
\eea
where,
\bea
B_{0,p}=\frac{1}{p!}\frac{\partial^p}{\partial s^p} B_0(s)\bigg|_{s\to 0}
~~~~
B_{1,p}=\frac{1}{p!}\frac{\partial^p}{\partial s^p} B_1(s)\bigg|_{s\to 0},
~~~~
r_{n,p}=\frac{1}{p!}\frac{\partial^p}{\partial s^p} R_n(s)\bigg|_{s\to 0}.
\eea
Note that not all terms in the summation in $A(t,s)$ in \eq{ts} contribute once we take the derivatives with respect to $s$. The lowest $n$  that contributes is $n=n_p$, which corresponds to the first  level whose highest exchanged spin is at least $p$.

The left hand side (LHS) of \eq{duality0} yields an infinite series,
\begin{align} 
   \frac{1}{p!}\frac{\partial^p}{\partial s^p} A(s,t)\bigg|_{s\to 0}=\sum_{n=1}^{\infty} \frac{R_n(t)}{(m_n^2)^{p+1}}
    \label{lhs}
\end{align}
which is a general Dirichlet series in $p+1$. We will use
several properties of these series to derive our main results.

Equating \eq{lhs} to \eq{rhs} we obtain the condition,
\bea
  \sum_{n=1}^{\infty} \frac{R_n(t)}{(m_n^2)^{p+1}}&=& B_{0,p}+B_{1,p} t+\sum_{n=n_p}^\infty r_{n,p}\left(\frac{1}{m_{n}^2-t}-\frac{1}{m_{n}^2}- \frac{t}{m_{n}^4}\right).
 \label{nullc}
\eea
If a general Dirichlet series converges at a real point $p=p_\star$,
it converges throughout the half-plane $\Re(p)>p_\star$ and
defines an analytic function there~\cite{tbook}.
Since the series on the LHS of \eq{nullc} converges at
$p=\lceil\alpha\rceil=2$ for each fixed real $t\leq0$, it is
analytic in $p$ for $\Re(p)>\lceil\alpha\rceil$. 

We thus analytically continue the RHS of \eq{nullc} to the whole region,  $\Re(p)> \lceil\alpha \rceil$, of the complex-$p$ plane,\footnote{In fact, as discussed in Sec.~\ref{sec:nevpick} and App.~\ref{carlson} we can do this continuation to the whole region $\Re(p)>J(0)$, where $J(t)$, the abscissa of convergence of the general Dirichlet series, will be defined in Sec.~\ref{sec:convexity}. }
\begin{equation}
    \sum_{n=1}^{\infty}\frac{R_n(t)}{(m_n^2)^{p+1}}
    = H(p,t)+\sum_{i=1}^\infty r_i(p)
    \left[
        \frac{1}{\mu_i(p)-t}
        -\sum_{k=0}^{K_i}\frac{t^k}{\mu_i(p)^{k+1}}
    \right].
    \label{null-smooth}
\end{equation}
We denote the function on the RHS above by
$g(p,t)$. Here $H(p,t)$ is entire in $t$ and the
integers $K_i$, which may also depend on $p$, are chosen to
ensure local uniform convergence away from the poles.
At integer values $p=N\geq \lceil \alpha \rceil$, comparison with \eq{nullc}
shows that we can choose $K_i=1$ for all $i$, in which case
$H(N,t)=B_{0,N}+B_{1,N}t$ and the $\mu_i(p)$ and  $r_i(p)$ reduce to the $m_n^2$ and $r_{n,N}$.  We define $\mu_0(p)$ to be 
the the pole of minimum modulus, i.e.,\footnote{If several poles have the same minimum modulus, we
choose the one with the largest real part and, if
necessary, the largest imaginary part.}
\bea
    |\mu_0(p)|=\min_i |\mu_i(p)|.
    \label{mu0}
\eea
At a given integer   $p\geq \lceil \alpha\rceil$  we have,
\bea\label{mu02}
\mu_0(p)=m^2_{n_{p}}.
\eea

Note that it is, in general, not possible to analytically continue a function to a larger region based only on  its values at  integer points. In App.~\ref{carlson} we show that our
general Dirichlet series satisfies certain growth conditions that allow us to use Carlson's theorem~\cite{Boas1954}.  Subject to these growth conditions,   this theorem implies that, for each fixed real $t\leq0$,  the values of
$g(p,t)$ at the integers $p\geq\lceil\alpha\rceil$ in \eq{nullc}
uniquely determine the interpolation in $p$. 

 We justify the form of $g(p,t)$ in
App.~\ref{carlson}, but let us give the basic idea here.
At integer values $p=N\geq\lceil\alpha\rceil$, $g(N,t)$ is
given by the RHS of \eq{nullc}, which admits a meromorphic
continuation to the whole complex-$t$ plane. It is natural
to expect that, as we move away from integer values of $p$
to complex values, the $t$-channel poles are promoted to
trajectories, $m_{i}^2\to\mu_i(p)$.

To make this intuition mathematically precise, we introduce
a few additional assumptions. We discuss these in
App.~\ref{carlson} and show that they have historical
precedent. The main assumption is that, for each fixed $p$ in the
common   half-plane of convergence of the general Dirichlet series for   real $t\leq 0$, the function
$g(p,t)$ admits a meromorphic continuation to the whole
complex-$t$ plane. Assuming   that the poles in
$t$ are simple---as appears to be the case for integer values of $p$ in \eq{nullc}---the form of $g(p,t)$ in \eq{null-smooth}
then follows from the Mittag--Leffler theorem. A further
motivation for these assumptions is that they allow us to
recover several standard results from bootstrap literature, as we shall
discuss in Ref.~\cite{longer}. 

It is important to emphasise that while \eq{nullc} follows
from the standard bootstrap assumptions, the derivation of
\eq{null-smooth} relies on these additional assumptions. Our
concavity bound on the spectrum of the leading spin states follows
directly from \eq{nullc} and does not rely on these additional
assumptions. The Nevanlinna--Pick bounds, on the other hand,
require the additional assumptions  of App.~\ref{carlson}.

\subsection{Duality constraint for the \texorpdfstring{$stu$}{stu}-symmetric case}

\begin{figure}[t]
\centering
\definecolor{contourcyan}{RGB}{44, 173, 200}
\begin{tikzpicture}[
    scale=0.88,
    >=Stealth,
    axis/.style={black, line width=1.15pt},
    contour/.style={contourcyan, line width=1.15pt},
    smallContour/.style={contourcyan, line width=0.85pt},
    ccwOval/.style={
        contour,
        postaction={decorate},
        decoration={
            markings,
            mark=at position 0.19 with {\arrow[xshift=5pt]{Stealth[length=10.5pt, width=7.5pt]}}
        }
    },
    cwSmall/.style={
        smallContour,
        postaction={decorate},
        decoration={
            markings,
            mark=at position 0.125 with {\arrow[xshift=2.2pt]{Stealth[length=4.5pt, width=3.8pt]}}
        }
    },
    physPole/.style={fill=red, draw=red, circle, inner sep=1.5pt},
    mathPole/.style={fill=blue, draw=blue, circle, inner sep=1.5pt},
    axisDot/.style={fill=black, circle, inner sep=0.75pt}
]

    \draw[axis, <->] (0, -3.85) -- (0, 4.15);
    \draw[axis, ->] (-6.00, 0) -- (-7.35, 0);
    \draw[axis] (-3.00, 0) -- (3.00, 0);
    \draw[axis, ->] (6.00, 0) -- (7.35, 0);

    \node[anchor=east] at (-0.18, 3.88) {$\operatorname{Im}\mu$};
    \node[anchor=north] at (7.00, -0.22) {$\operatorname{Re}\mu$};
    \node[anchor=base] at (2.15, 3.78) {$\frac{A^{stu}(\mu, t)}{\mu^3(\mu-s)}$};
    \draw[axis] (6.15, 4.12) -- (6.15, 3.58) -- (6.75, 3.58);
    \node at (6.45, 3.86) {$\mu$};

    \draw[ccwOval] (0,0) ellipse [x radius=6.00, y radius=3.15];
    \node[anchor=south] at (-1.85, 3.22) {$C_\infty$};

    \node[mathPole] at (2.30, 1.75) {};
    \node[anchor=west, inner sep=4pt] at (2.30, 1.75) {$s$};

    \node[mathPole] at (0, 0) {};
    \draw[cwSmall] (0, 0) ++(90:0.30) arc [start angle=90, delta angle=-360, radius=0.30];
    \node[anchor=base west, inner sep=1.5pt] at (0.08, 0.56) {$C_0$};
    \node[anchor=base west, inner sep=1.5pt] at (0.08, -0.72) {\footnotesize $0$};

    \foreach \x/\lbl/\plbl in {
        1.60/C_1/m_1^2,
        3.00/C_2/m_2^2,
        4.50/C_n/m_n^2
    }{
        \node[physPole] at (\x, 0) {};
        \draw[cwSmall] (\x, 0) ++(90:0.30) arc [start angle=90, delta angle=-360, radius=0.30];
        \node[anchor=base] at (\x, 0.56) {$\lbl$};
        \node[anchor=base] at (\x, -0.72) {\footnotesize $\plbl$};
    }

    \foreach \x/\lbl/\plbl in {
        -1.60/\tilde{C}_1/-t-m_1^2,
        -3.00/\tilde{C}_2/-t-m_2^2,
        -4.50/\tilde{C}_n/-t-m_n^2
    }{
        \node[physPole] at (\x, 0) {};
        \draw[cwSmall] (\x, 0) ++(90:0.30) arc [start angle=90, delta angle=-360, radius=0.30];
        \node[anchor=base] at (\x, 0.56) {$\lbl$};
        \node[anchor=base] at (\x, -0.72) {\footnotesize $\plbl$};
    }

    \foreach \x in {3.50, 3.75, 4.00, 5.02, 5.32, 5.62}{
        \node[axisDot] at (\x, 0) {};
        \node[axisDot] at (-\x, 0) {};
    }

\end{tikzpicture}
\caption{The analytic structure of the integrand in \eq{integrand2} in the complex-$\mu$ plane for fixed $t\leq0$. The poles in red are the poles of $A(\mu,t)$ at each $\mu=m_n^2, -t-m_n^2$. The blue dots at $\mu=0, \mu=s$ are   additional poles of the integrand. }
\label{fig:main_contour2}
\end{figure}

In order to derive the duality constraint for the $stu$-symmetric case,
we start with the thrice-subtracted dispersion relation for the
pole-subtracted amplitude in \eq{subtract}. We perform the contour
integral
\bea
    \frac{1}{2\pi i}\oint_{\mathcal{C}}
    \frac{A(\mu,t)}{\mu^3(\mu-s)}\,d\mu
    \label{integrand2}
\eea
over the contour, ${\cal C}=C_0+C_1+C_2+\cdots \tilde{C}_1+\tilde{C}_2+\cdots C_{\infty}$, shown in Fig.~\ref{fig:main_contour2}. In addition to the $s$-channel poles at $s=m_n^2$, we now have
$u$-channel poles at $s=-m_n^2-t$. The polynomial bound in
\eq{pbound} with $\alpha=3$ ensures that the integral over $C_\infty$ vanishes. Once again all our  conclusions can be generalized to any choice of $\alpha$. Using Cauchy's
theorem we obtain,
\begin{equation}
\begin{aligned}
    A(s,t)=\sum_{a=0}^{2}B_a(t)s^a
    +\sum_{n=1}^{\infty}R_n(t)\Biggl[&
    \frac{1}{m_n^2-s}
    -\sum_{k=0}^{2}\frac{s^k}{(m_n^2)^{k+1}}\\
    &+\frac{1}{m_n^2+s+t}
    -\sum_{k=0}^{2}\frac{(-s)^k}{(m_n^2+t)^{k+1}}
    \Biggr],
\end{aligned}
\label{Astu}
\end{equation}
which is valid for fixed $t\leq0$ away from $t=-m_n^2$, with
\begin{equation}
    B_0(t)=A(0,t),\qquad
    B_1(t)=\left.\frac{\partial A(s,t)}{\partial s}\right|_{s\to 0},
    \qquad
    B_2(t)=\left.\frac{1}{2}\frac{\partial^2 A(s,t)}{\partial s^2}
    \right|_{s\to 0}.
\end{equation}
To obtain the duality constraint, we once again require,
\begin{equation}
    \left.\frac{1}{p!}\frac{\partial^p A(s,t)}{\partial s^p}\right|_{s\to 0}
    =\left.\frac{1}{p!}\frac{\partial^p A(t,s)}{\partial s^p}\right|_{s\to 0},
    \label{dualityu}
\end{equation}
with integer $p\geq3$. As we show in App.~\ref{stu} this condition
leads to,
\begin{equation}
    \begin{aligned}
    &\sum_{n=1}^\infty\frac{R_n(t)}{(m_n^2)^{p+1}}
      +(-1)^p\sum_{n=n_0}^\infty\frac{R_n(t)}{(m_n^2+t)^{p+1}}\\
    &\qquad=\sum_{a=0}^{2}B_{a,p}t^a
      +\sum_{n=n_p}^\infty r_{n,p}\left(
        \frac{1}{m_n^2-t}-\sum_{k=0}^{2}\frac{t^k}{(m_n^2)^{k+1}}
      \right)+\delta_p(t),
    \end{aligned}
    \label{null-cu}
\end{equation}
where
\begin{equation}
    B_{a,p}=\left.\frac{1}{p!}\frac{\partial^p B_a(s)}{\partial s^p}\right|_{s\to 0},
    \quad a=0,1,2,\qquad
    r_{n,p}=\left.\frac{1}{p!}\frac{\partial^p R_n(s)}{\partial s^p}\right|_{s\to 0}.
    \label{stu-coefficients}
\end{equation}
Here $n_p$ is again the lowest level for which the Taylor coefficient
$r_{n,p}$ is non-vanishing, whereas $n_0$ is any positive integer
sufficiently large that $m_{n_0}^2+t>0$. Notice that there is no
upper bound on $n_0$. For a fixed choice of $n_0$, the above
expression is valid for $-m_{n_0}^2<t\leq0$. Finally, $\delta_p(t)$ is
the analytic remainder defined in App.~\ref{stu} for fixed $n_0$.

The most important difference between \eq{nullc} and \eq{null-cu}
is the second term on the LHS of the latter. The sum in this term
defines another general Dirichlet series with $m_n^2$ replaced by
$m_n^2+t$ for all $n\geq n_0$. The phase factor
$(-1)^p=e^{i\pi p}$, however, prevents us from applying Carlson's theorem
directly to the full LHS of \eq{null-cu}, as the phase
grows as $e^{\pi|\Im p|}$ along the negative imaginary axis and violates the required growth conditions; see App.~\ref{carlson}.

If we treat even and odd $p$ separately, the LHS of \eq{null-cu}
gives the sum and difference, respectively, of the two general
Dirichlet series at these integer values. Both combinations satisfy
the growth conditions required by Carlson's theorem, as discussed
in App.~\ref{carlson}. This allows us to perform two separate
Carlson interpolations, 
\begin{align}
    \sum_{n=1}^\infty\frac{R_n(t)}{(m_n^2)^{p+1}}
    +\sum_{n=n_0}^\infty\frac{R_n(t)}{(m_n^2+t)^{p+1}}
    &=g(p,t),\label{even}\\
    \sum_{n=1}^\infty\frac{R_n(t)}{(m_n^2)^{p+1}}
    -\sum_{n=n_0}^\infty\frac{R_n(t)}{(m_n^2+t)^{p+1}}
    &=\tilde{g}(p,t),\label{odd}
\end{align}
 where the former (latter) reduces to \eq{null-cu} for even (odd) $p$. As discussed in App.~\ref{stu} the LHS of \eq{even} and \eq{odd}
define analytic functions for $\Re(p)>\lceil \alpha \rceil$.

Under the assumptions discussed in App.~\ref{carlson}, 
we can once again use the Mittag--Leffler theorem to 
write, for fixed $p$ with $\Re(p)>\lceil \alpha\rceil$,\footnote{  As in the $st$-symmetric case, we show in App.~\ref{carlson}, that  we can take any $p$ with  $\Re(p)>J(0)$, where $J(t)$, the abscissa of convergence of the general Dirichlet series to be defined in Sec.~\ref{sec:convexity}. While in this work we do not require \eq{odd}
 and an interpretation of $\tilde{g}(p,t)$, it would play an important  role in obtaining some of the results of Ref.~\cite{longer}.}
\begin{equation}
    g(p,t)=H(p,t)+\sum_i r_i(p)
    \left[
        \frac{1}{\mu_i(p)-t}
        -\sum_{k=0}^{K_i}\frac{t^k}{\mu_i(p)^{k+1}}
    \right].
    \label{null-smoothu}
\end{equation}
Here $H(p,t)$ is analytic in $t$ for 
$\Re(t)>-m_{n_0}^2$ and the integers $K_i$, which
may also depend on $p$, are chosen to ensure local uniform
convergence of the sum away from the poles. As discussed
in App.~\ref{carlson}, $n_0$ can be made arbitrarily 
large and all the dependence on it  can be absorbed 
into $H(p,t)$.
At even integer values $p=N\geq 4$, comparison with 
\eq{null-cu} shows that we can choose $K_i=2$ for all 
$i$, in which case
\begin{equation}
    H(N,t)=\sum_{a=0}^{2}B_{a,N}t^a+\delta_N(t).
\end{equation}
Furthermore, the pole positions $\mu_i(N)$ and the 
corresponding residue functions $r_i(N)$ coincide with 
the squared masses $m_n^2$ and Taylor coefficients 
$r_{n,N}$, respectively, of the contributing levels. 
 Once again we define $\mu_0(p)$ to be the $\mu_i(p)$ with the minimum modulus,\footnote{We  use the same criterion as the $st$-symmetric case to pick one $\mu_i(p)$ if more than one have the smallest modulus.}
\bea
    |\mu_0(p)|=\min_i |\mu_i(p)|.
    \label{mu0u}
\eea
For even integer values of $p\geq \lceil \alpha \rceil$,
\bea\label{mu0u2}
    \mu_0(p)=m_{n_p}^2.
\eea
At odd integers the values of these functions have no interpretation in terms of the physical quantities on the RHS of \eq{null-cu}. At odd integer values of $p$ it is $\tilde{g}(p,t)$ 
in \eq{odd} that matches the RHS of \eq{null-cu}.

As in the $st$-symmetric case, the concavity bound follows
entirely from \eq{null-cu} and other standard bootstrap
assumptions, while the Nevanlinna--Pick bounds require
the additional assumptions of App.~\ref{carlson} used
to derive \eq{null-smoothu}.


\section{Concavity bound on the spectrum of the leading spin states}

\label{sec:convexity}

We now explore the implications of the duality constraints in \eq{null-smooth} and \eq{even} and unitarity, i.e.  the positivity of the couplings in \eq{unit}. The main idea of duality is that the divergence of the infinite series in $t$ on the LHS of these equations is related to the presence of the $t$-channel poles  on their RHS. In this section we make this idea mathematically  precise. This would finally result in the concavity bound advertised in the introduction. First, we discuss the $st$-symmetric case and then the $stu$-symmetric case.

\subsection{The $st$-symmetric case} 

We analyse the region of convergence of the left hand side of \eq{null-smooth} in the complex-$p$ plane. Although \eq{null-smooth} has been derived  for  $t \leq 0$, the general Dirichlet series on  the LHS can be convergent even for $t>0$,\footnote{As we shall see in Ref.~\cite{longer} this equation  can be obtained even for $t> 0$  provided we work  with  a dispersion relation with more subtraction terms and then take enough derivatives with respect to $s$.}  albeit in a smaller region in the complex-$p$ plane.
For $t>0$, the abscissa of convergence in $p$ is given by
Cahen's formula~\cite{tbook},\footnote{The
shift by $-1$ arises because the series in \eq{null-smooth}
is written in the variable $p+1$. For non-negative coefficients
the displayed formula holds for $J(t)\geq-1$ which is the case we are interested in.}
\begin{align}
 J(t)= \limsup_{n \to \infty} \frac{\log|\sum_{i=1}^n R_i(t)|}{\log (m_n^2)}-1,
 \label{jt}
\end{align}
i.e. the series converges  in the region,
\begin{align}
\Re(p)>J(t),
\label{roc1}
\end{align}
while it diverges for $\Re(p)<J(t)$. On the boundary
$\Re(p)=J(t)$ the series may or may not converge.
Since $R_n(t)>0$ for $t>0$, Landau's
theorem~\cite{tbook} implies that the real point
$p=J(t)$ is a singularity of the sum whenever $J(t)$ is finite.
As we show below, the convergence boundary is related to the
first $t$-channel pole on the RHS of \eq{nullc}. This will allow us to relate the properties of $J(t)$---that arise from its definition in \eq{jt} and unitarity---to those of  the mass spectrum.

\subsubsection{Properties of $J(t)$}

The definition of $J(t)$ in \eq{jt} and unitarity imply many interesting mathematical properties that this function must satisfy. Recall that unitarity implies that
the residue functions, $R_n(t)$, can be written as a positive sum of Legendre polynomials. They are thus entire functions in $t$ with only non-negative coefficients in their Taylor expansion; see Sec.~\ref{constraints}. Together with the definition  in \eq{jt}, this implies that $J(t)$ is non-decreasing and continuous for $t>0$.\footnote{As the $R_n(t)$ have non-negative Taylor coefficients, the
partial sums in \eq{jt} are non-decreasing for $t>0$, and hence so is
$J(t)$. H\"older's inequality shows that the logarithm of each partial
sum is convex in $\log t$. This convexity passes to the $\limsup$ in
\eq{jt}, so $J(t)$ is continuous on for any finite, $t>0$. Note that, this is true only assuming \eq{jt} is the correct expression  which is the case for, $J(t)\geq-1$.}

The definition in \eq{jt}, however, does not require $J(t)$  to be a smooth function. For example, consider the case where,
 \bea\label{kink}
 |\sum_{i=1}^n R_i(t)|\sim ((m_n^2)^{a(t)+1}+ (m_n^2)^{b(t)+1})
 \eea
 $a(t)$ and $b(t)$ being increasing functions with $b(t)\leq a(t)$  for $t\leq t_0$ and  $b(t)> a(t)$ for $t>t_0$. As  $m_n^2\to \infty$, the value of  the limit  changes from $J(t)=a(t)$ for $t\leq t_0$ to $J(t)=b(t)$ for $t>t_0$ which will generally result in a kink at $t=t_0$. This is, in fact, what happens if the amplitude is   the sum of two Veneziano amplitudes with different slopes  for the leading trajectories that intersect at some positive $t$.

To obtain additional implications of unitarity on $J(t)$ we use the observation made in Ref.~\cite{Caron-Huot:2016icg}, that the logarithm of a positive sum of Legendre polynomials in \eq{res2} is non-decreasing and convex with respect to $\theta$,
\bea
\label{convexth}
\frac{\partial}{\partial \theta_i}\log \left(\sum_l c_{i,l} P_l (\cosh \theta_i)\right)\geq0,~~~~~~\frac{\partial^2}{\partial \theta_i^2}\log \left(\sum_l c_{i,l} P_l (\cosh \theta_i)\right)\geq0.
\eea
where we have defined, 
\bea \label{cosh}
\cosh \theta_i= 1 + \frac{2 t}{m_i^2}.
\eea
Using \eq{res2} and \eq{convexth}  we then have,
\bea
\frac{\partial}{\partial v_k}  \log R_{i}(t(v_k))\geq 0,~~~~~~\frac{\partial^2}{\partial v_k^2}  \log R_{i}(t(v_k))\geq 0,
\eea
 where,
 \bea \label{vk}
 v_k=m_k {\rm~arcsinh} \frac{\sqrt{t}}{m_k}
 \eea
 is  proportional to $\theta_k$ defined in \eq{cosh}. The above inequality holds for all $i \geq k$. While the $i=k$ case is straightforward, to obtain this inequality for $i>k$  we have used the positivity of the first and second derivative of $\theta_i$ with respect to $v_k$. We now use  the mathematical fact  that if the logarithm of a set of  positive functions is convex with respect to a variable, the logarithm of their sum is also convex with respect to that variable. In our case this implies,
\bea \label{jk}
\frac{\partial^2}{\partial v_k^2}  \frac{ \log \left(\sum_{i=k}^n R_{i}(t(v_k))\right)}{\log (m_n^2)} &\geq &0.
\eea
Notice that excluding the first $(k-1)$ terms from  the summation in \eq{jt} does not alter $J(t)$ which can thus be written as,\footnote{This is because if we replace the first $k-1$ coefficients of a general Dirichlet series by 0, for a given $p$ it remains divergent (convergent) if it was divergent (convergent) initially. Thus, this procedure cannot alter the abscissa of convergence.}
\bea \label{onlytail}
J(t)=
\limsup_{n\to\infty}
\frac{\log\!\left(\sum_{i=k}^{n} R_i(t)\right)}
     {\log(m_n^2)}-1.
\eea
Since the defining inequality for convexity is preserved
under the limsup, \eq{jk} implies that $J(t(v_k))$ is
a convex function of $v_k$. In particular, wherever
this function is twice differentiable, we have,
\bea
\frac{\partial^2}{\partial v_k^2}  J(t(v_k)) &\geq&0.
\eea
 As this property holds for all $k$, we now take the limit $k \to \infty$     at a fixed value of the variable $v_k=v$, which gives, $t = m_k^2 {\rm sinh}^2(v/m_k) \to v^2$.
We thus conclude that $J(t)$ is a convex function
of $\sqrt{t}$. At points where $J(t)$ is twice
differentiable, this implies,
\begin{equation}\label{convexity}
\frac{\partial}{\partial t}\left(\sqrt{t} \frac{\partial  J(t)}{\partial t}\right)\geq 0.
\end{equation}
Note that the already established non-decreasing property along with \eq{convexity} implies that $J(t)$ is strictly increasing,
\bea\label{strict}
J'(t)>0.
\eea
wherever  the derivative is defined and $J(t) > J(0)$.\footnote{This can be understood as follows. If $J(t)$ is merely non-decreasing it is allowed to increase for a while then plateau to a constant value and then increase again. The convexity requirement on $J(t)$, however, will be violated as its slope would have
to decrease at the onset of the plateau. If $J(t)>J(0)$ it implies that the function has started increasing and thus must keep increasing.} The condition in \eq{convexity} also implies that the above derivative is finite for any finite $t>0$.

\subsubsection{Sequential spin constraint and the concavity bound} 

An alternative way to analyse the convergence of the LHS of \eq{null-smooth} is to treat it as a Taylor series in $t$.\footnote{Mathematically this requires us to interchange the sum over mass levels and the sum over
powers of $t$. As the Taylor coefficients of $R_n(t)$
are non-negative, for real $p$ and $t>0$ we can
interchange the order of the summations by Tonelli's theorem.} The RHS of \eq{nullc} then implies that, for a given integer $p=p_\star \geq \lceil \alpha\rceil$, this series converges for  any positive real $t<m_{n_p}^2$ and diverges for $t>m_{n_p}^2$.

Using  \eq{roc1} we can then conclude,
\begin{align}
J(t)&\leq p~~~~\text{for } 0<t<m_{n_p}^2,\\
J(t)&\geq p~~~~\text{for } t>m_{n_p}^2.
\end{align}
The continuity of $J(t)$ then implies,
\begin{equation}
\label{leftinv1}
J(m_{n_p}^2)=p.
\end{equation}
which is valid for all integers, $p\geq \lceil \alpha \rceil$.

 The relation in \eq{leftinv1} along with the non decreasing nature of $J(t)$ has important consequences for the spectrum of particles. It implies  that for any two integers, $q>p\geq \lceil \alpha \rceil$,
  \bea
  m^2_{n_{q}}>m_{n_p}^2.
  \eea
  Recall that $n_p$ is defined as the first level when a spin greater than or equal to $p$ appears. The above equation implies that $n_{q} \neq  n_p$ for any $q>p$ which implies: (1)    spin-$p$ and spin-$q$ particles cannot appear for the first time at the same level, and (2) it cannot be the case that  there are no  particles in the spectrum for certain spins $j\geq \lceil \alpha\rceil$. The latter possibility is excluded because it would have implied $m^2_{n_{j+1}}=m_{n_j}^2$. This implies that for $p \geq \lceil \alpha\rceil$,  $n_p$ is, in fact,  the first level at which the lightest spin $p$ particle  appears and $m_{n_p}^2$ is its squared mass. These set of lightest spin $p$ particles for $p \geq \lceil \alpha\rceil$ are  the  the leading spin states discussed in the introduction. The  mass of the leading spin-$p$ particle is thus, $M_p=m_{n_p}$.  One way to summarise these results is  as follows: 
\begin{itemize}
   \item \textbf{Sequential Spin Constraint ($st$-symmetric case):} Particles with spins of all  integer values $p\geq\lceil\alpha\rceil$ must exist in the spectrum. The masses of the leading spin states satisfy, 
   \bea
   M_{p_1} <M_{p_2}~~~~~{\rm for~~~~}\lceil \alpha\rceil \leq p_1<p_2
   \eea
\end{itemize}
\noindent This property  was  first derived by applying bootstrap techniques on the space of EFT Wilson coefficients in~\cite{Berman1, Berman:2024owc}.
  
Next, we find the implications of the convexity of $J(t)$ with respect to $\sqrt{t}$ that we established above \eq{convexity}. The function $F(M)= J(M^2)$   is convex with respect to $M$ and gives, $F(M_{p})=p$, i.e.  this function passes through the coordinates of all the leading spin states in the spin-mass plane. Being a convex function $F(M)$ satisfies,
\begin{equation}
\frac{F(M_p)-F(M_{p-1})}{M_p-M_{p-1}}
\geq
\frac{F(M_{p-1})-F(M_{p-2})}{M_{p-1}-M_{p-2}}.
\end{equation}
as $M_{p-2}<M_{p-1}<M_p$. Using $F(M_p)=p$, this implies the concavity bound for the masses of the leading spin states:

\begin{itemize}
   \item  \textbf{Concavity bound:}
   \bea\label{concavdis} M_p \leq 2 M_{p-1}-M_{p-2}~~~~~{\rm for~~~~}p\geq\lceil \alpha\rceil +2
   \eea
\end{itemize}

\noindent Note that to obtain this result we have used only \eq{nullc} and not the interpolation  of the RHS in \eq{null-smooth}. 

\subsubsection{Concavity of $\sqrt{\mu_0(p)}$} 
\label{stconcav}
We now establish a relationship between $J(t)$ and the function
$\mu_0(p)$ defined in \eq{mu0}. Once again we analyse the
convergence of the LHS of \eq{null-smooth} by treating it as
a Taylor series in $t$, but now for general real $p>J(0)$.
As this Taylor series has only non-negative coefficients,
Pringsheim's theorem~\cite{Flajolet2009}
implies that there must be a singularity on the positive
real axis at its radius of convergence. By the definition
of $\mu_0(p)$ and \eq{null-smooth}, this singularity must
be the pole at $t=\mu_0(p)$. We can therefore conclude
that on the non-negative real axis the series converges
precisely for,
\begin{align}
0 <t<\mu_0(p).
\label{roc2}
\end{align}
  Using the fact that  \eq{roc1} and \eq{roc2} must define the same region on the real $t$-line we then conclude,
  \bea
  J(\mu_0(p))=p.
  \label{leftinverse}
  \eea
 In general, the above equation is valid for all real $p>J(0)$. 
 Using the fact that $J(t)$ is a strictly increasing function for $J(t)>J(0)$, we conclude from \eq{leftinverse} that  $J(t)$ and   $\mu_0(p)$ are mutual inverses for $p>J(0)$. The strictly increasing nature of $J(t)$ in \eq{strict} also implies that $\mu_0(p)$ is   strictly increasing in this region. We can  rewrite the condition in \eq{convexity} as the requirement that $\sqrt{\mu_0(p)}$ is concave. Wherever it is twice differentiable we have,
\bea
\frac{\partial^2\sqrt{\mu_0(p)}}{\partial p^2}&\leq & 0,
\label{concavitymu}
\eea
 Recall that for integer values of $p\geq \lceil \alpha \rceil$,  $\mu_0(p)= m^2_{n_p}$, see \eq{mu02}. From previous discussion we know that, $m^2_{n_p}$ is nothing but the mass squared  of leading spin-$p$ particle, i.e.   $M_0(p)= \sqrt{\mu_0(p)}= M_p$. Taking successive integer values of $M_0(p)$ at  $p=J-1, J, J+1$ we can derive   \eq{concavdis} from  \eq{concavitymu}. The condition in \eq{concavitymu} implies that asymptotically the  mass of the leading spin states can grow at most linearly with spin.

\subsection{The $stu$-symmetric case}

The LHS of \eq{even} is the sum of two general Dirichlet series.
Applying Cahen's formula as in \eq{jt} to each series for $t>0$
gives the two abscissae of convergence,
\bea
 J_1(t)&=& \limsup_{n \to \infty} \frac{\log|\sum_{i=1}^n R_i(t)|}{\log (m_n^2)}-1\nn\\
  J_2(t)&=& \limsup_{n \to \infty} \frac{\log|\sum_{i=n_0}^n R_i(t)|}{\log (t+m_n^2)}-1.
 \label{jt12u}
\eea
  These expressions hold as long as $J_i(t) \geq -1$. The two abscissae of convergence are in fact equal,  $J(t)=J_1(t)=J_2(t)$. This is because in both the   expressions, the tail of the  summation over $R_n(t)$ is the same in the numerator. Moreover,  the denominators are also equal in the $n \to \infty$ limit. As in \eq{onlytail} it is only the tail of the  summation over  $R_n(t)$  that determines the final value of   $J_2(t)$ in the $n \to \infty$ limit.  

The abscissa of convergence  of  the whole LHS in \eq{even} is then simply, 
\bea
 J(t)= \limsup_{n \to \infty} \frac{\log|\sum_{i=1}^n R_i(t)|}{\log (m_n^2)}-1.
 \label{jtu}
 \eea
This is because it is clear that the LHS of \eq{even} converges for,
\bea\label{rocu}
p> J(t)
\eea
as in this case each of  the series converges, and diverges for $p<J(t)$, where both series diverge.  

Given that the expression for $J(t)$ in \eq{jtu} is formally the same as that in the  $st$-symmetric case, the  properties  of $J(t)$ derived in the previous subsection hold in this case too. In particular, $J(t)$ is non-decreasing and convex
with respect to $\sqrt{t}$ for $t\geq0$, and strictly
increasing wherever $J(t)>J(0)$. Wherever it is twice differentiable we have,
\bea\label{convexityu}
\frac{\partial}{\partial t}\left(\sqrt{t} \frac{\partial  J(t)}{\partial t}\right)\geq 0, \qquad J'(t)>0,
\eea
where the second inequality holds wherever $J(t) > J(0)$ and the derivative is finite for finite $t$.

\subsubsection{Sequential spin constraint and the concavity bound} 

As in the $st$-symmetric case, we would now like to
analyse the convergence of the LHS of \eq{even} in a
different way, i.e. by treating it as a Taylor series
in $t$. There is, however, a slight subtlety in the
$stu$-symmetric case as the Taylor coefficients of the
second series on the LHS of \eq{even} are no longer
guaranteed to be non-negative.

To this end, let us first rewrite the LHS of \eq{even}
as twice the first series plus the difference between
the two series,
\bea
g(p,t)&=&2\sum_{n=1}^{\infty}
\frac{R_n(t)}{(m_n^2)^{p+1}}+\mathcal{E}_p(t),
\label{even-rewrite}
\eea
where
\bea
\mathcal{E}_p(t)&=&
-\sum_{n=1}^{n_0-1}
\frac{R_n(t)}{(m_n^2)^{p+1}}\nn\\
&&+\sum_{n=n_0}^{\infty}
\frac{R_n(t)}{(m_n^2)^{p+1}}
\left[\left(1+\frac{t}{m_n^2}\right)^{-p-1}-1\right].
\eea
The important observation here is that the infinite
series in $\mathcal{E}_p(t)$ is less divergent than
the first term on the RHS of \eq{even-rewrite}.
In fact, $\mathcal{E}_p(t)$ is analytic even in a
neighbourhood of the point where the first series
starts diverging.\footnote{To see this, notice that
for large $m_n^2$,
\bea
\left(1+\frac{t}{m_n^2}\right)^{-p-1}-1
=-\frac{(p+1)t}{m_n^2}
+O\left(\frac{t^2}{m_n^4}\right).
\nn
\eea
Thus, we have an additional suppression by a factor
of $1/m_n^2$ in the summand of the infinite series
in $\mathcal{E}_p(t)$. Let $t_\star$ be the radius
of convergence of the first series in
\eq{even-rewrite} as a Taylor series in $t$, for
a given real $p>J(0)$. By continuity of $J(t)$
we have $J(t_\star)=p$ and we can thus choose a
small $\epsilon>0$ such that
$J(t_\star+\epsilon)<p+1$. This implies that
\bea
\sum_{n=1}^{\infty}
\frac{R_n(t_\star+\epsilon)}{(m_n^2)^{p+2}}
<\infty.
\nn
\eea
Using the fact that $|R_n(t)|\leq R_n(t_\star+\epsilon)$
for $|t|\leq t_\star+\epsilon$ and choosing $n_0$
sufficiently large that $m_{n_0}^2>t_\star+\epsilon$,
we see that the series in $\mathcal{E}_p(t)$ converges
absolutely and uniformly in this disc.}

Thus, as far as determining the position of the
first singularity in $t$ is concerned, we need only
consider the first term on the RHS of
\eq{even-rewrite}. We can now proceed in precisely
the same way as in the $st$-symmetric case. The RHS
of \eq{null-cu} then implies that, for a given even
integer $p\geq\lceil\alpha\rceil$, this series
converges for $0<t<m_{n_p}^2$ and diverges for
$t>m_{n_p}^2$. Using \eq{rocu} we can then conclude,
\begin{align}
J(t)&\leq p~~~~\text{for } 0<t<m_{n_p}^2,\\
J(t)&\geq p~~~~\text{for } t>m_{n_p}^2.
\end{align}
The continuity of $J(t)$ again implies,
\begin{equation}\label{jmnpu}
J(m_{n_p}^2)=p,
\end{equation}
which is  valid for all even integers, $p\geq \lceil \alpha \rceil$.

We have for any two even integers, $q>p\geq \lceil \alpha \rceil$,
  \bea
  m^2_{n_{q}}>m_{n_p}^2.
  \eea
  This again implies that for any even $p \geq \lceil \alpha\rceil$,  $n_p$ is, in fact,  the first level at which the lightest spin $p$ particle  appears and $m_{n_p}^2$ is its squared mass. The mass of  the leading spin-$p$ particle is thus, 
$M_p=m_{n_p}$.

 These conclusions reproduce  the Sequential Spin Constraint (SSC) for $stu$-symmetric amplitudes\cite{Berman1, Berman:2024owc}, 
\begin{itemize}
   \item \textbf{Sequential Spin Constraint ($stu$-symmetric case):} Particles with spins of all  even integer values $p\geq\lceil\alpha\rceil$ must exist in the spectrum. The masses of the leading spin states satisfy, 
   \bea
   M_{p_1} <M_{p_2}~~~~~{\rm for~~~~}\lceil \alpha\rceil \leq p_1<p_2
   \eea
\end{itemize}

The concavity bound on the masses of the leading spin states arises in much the same way as in the $st$-symmetric case from  the convexity of $J(t)$ with respect to $\sqrt{t}$; see \eq{convexityu}. We define the function $F(M)= J(M^2)$ that is convex with respect to $M$ and satisfies, $F(M_{p})=p$. As $F(M)$ is a convex  function it  satisfies for the masses of three consecutive leading spin states, $M_{p-4}<M_{p-2}<M_{p}$,
\begin{equation}
\frac{F(M_p)-F(M_{p-2})}{M_p-M_{p-2}}
\geq
\frac{F(M_{p-2})-F(M_{p-4})}{M_{p-2}-M_{p-4}}.
\end{equation}
 Using $F(M_p)=p$ this implies the concavity bound,
\begin{itemize}
   \item  \textbf{Concavity bound:}
   \bea\label{concavdisU} M_p \leq 2 M_{p-2}-M_{p-4} \eea
\end{itemize}
Once again to obtain this result we have used only \eq{null-cu} and not the interpolation  of the RHS in \eq{even}. 
\subsubsection{Concavity of $\sqrt{\mu_0(p)}$} 
We now relate the nearest $t$-channel pole,
$\mu_0(p)$, in \eq{even} to $J(t)$ and translate
the conditions in \eq{convexityu} to conditions on
$\mu_0(p)$. Once again we analyse the convergence of
the LHS of \eq{even} by treating it as a Taylor series
in $t$, but now for general real $p>J(0)$.

Recall that the argument presented below
\eq{even-rewrite} regarding the analyticity of
$\mathcal{E}_p(t)$ holds also for non-integer values
of $p$. Thus, as far as determining the position of
the first singularity in $t$ is concerned, we can
once again restrict ourselves to the first term on
the RHS of \eq{even-rewrite}. As this series has
only non-negative Taylor coefficients, we can apply
Pringsheim's theorem in precisely the same way as
in Sec.~\ref{stconcav} to conclude that the  
singularity on the real line must the pole, $t=\mu_0(p)$. Following the same line of
argument as in Sec.~\ref{stconcav}, we thus obtain
\bea
 J(\mu_0(p))=p,
 \label{leftinverseU}
\eea
which is valid for all real $p>J(0)$. As $J(t)$ is strictly increasing, this implies that in this region $J(t)$ and $\mu_0(p)$ are mutual inverses and that $\mu_0(p)$ is also strictly increasing.

Using the fact that $J(t)$ and $\mu_0(p)$ are mutual inverses   for  $p>J(0)$  we rewrite the first equation in \eq{convexityu} as follows,
\bea\label{concavityu}
\frac{\partial^2\sqrt{\mu_0(p)}}{\partial p^2}&\leq & 0
\eea
Once again, $M_0(p)= \sqrt{\mu_0(p)}=M_p$ is the mass of the leading spin-$p$ particle. Taking three successive even  integer values,   $p=J-4, J-2, J$ the concavity of $M_0(p)= \sqrt{\mu_0(p)}$ in \eq{concavityu} then implies \eq{concavdisU}. Once again the above concavity condition implies that asymptotically the mass squared  of the leading spin-$p$ particles cannot have faster than quadratic growth.

The relation, $J(M_p^2)=p$ in  \eq{leftinverse} and \eq{leftinverseU}  is a precise realisation of the idea of duality: the position of the $t$-channel poles is related to points where the LHS of \eq{nullc} and \eq{null-cu} start diverging. The fact that $J(t)$ passes through all the leading spin states in the spin vs squared mass
plane is a familiar property of the leading Regge trajectory in Regge physics. As we will discuss  in Sec.~\ref{regge}, the function $J(t)$ defined here, in fact, precisely the leading Regge trajectory that controls the asymptotic behavior of the amplitude.
\section{Nevanlinna–Pick bounds on the mass spectrum}
\label{sec:nevpick}

In this section we derive new bounds on the functions
$\mu_i(p)$ using the analyticity of $g(p,t)$ in
\eq{null-smooth} and \eq{even} in the interior of the
region of convergence of the general Dirichlet series.
We have already established in Sec.~\ref{sec:duality}
that, in the $st$-symmetric case, $g(p,t)$ is analytic
in $p$ for $\Re(p)>\lceil\alpha\rceil$ and any fixed
real $t\leq0$. In the $stu$-symmetric case the same
holds for $-m_{n_0}^2<t\leq0$, where
$m_{n_0}^2$ can be made arbitrarily large.
This already has strong implications for the form of
the  trajectories $\mu_i(p)$. Using the expressions
for the abscissa of convergence in \eq{jt} and \eq{jtu},
together with unitarity, we can establish analyticity
in a larger region.

\subsection{Region of analyticity of $g(p,t)$ and bounds on $\mu_i(p)$} 

 We first discuss the $st$-symmetric case and then the $stu$-symmetric one. First, we show that $g(p,t)$ is analytic in the region, $\Re(p)>  J(0)$ for all real $t \leq 0$. This follows from the definition of $R_n(t)$ in \eq{res2}. Notice that the argument of the Legendre Polynomials, $P_j(1+2 t /m_n^2)$ for $t\leq 0$  and sufficiently large $m_n^2$ lies between $-1$ and $1$. In this range the Legendre polynomials are bounded, $|P_j(1+2 t /m_n^2)|\leq1$. This implies that $|R_n(t)|\leq R_n(0)$ for any $t\leq 0$ and sufficiently large $n$. Thus, for any $\sigma>J(0)$ and $\Re(p)\geq\sigma$,
we have, for sufficiently large $N$,
\bea\label{rocarg}
\sum_{n=N}^{\infty}
\left|\frac{R_n(t)}{(m_n^2)^{p+1}}\right|
\leq
\sum_{n=N}^{\infty}
\frac{R_n(0)}{(m_n^2)^{\sigma+1}}
<\infty.
\eea
Since the finitely many omitted terms are entire functions
of $p$, we can conclude that the general Dirichlet series
on the LHS of \eq{null-smooth} converges absolutely and
locally uniformly for $\Re(p)>J(0)$. This implies that $g(p,t)$ is analytic in $p$ throughout the region, 
for $\Re(p)>J(0)$ and $t \leq 0$.  Another way to state this result is, $J(t) \leq J(0)$ for   $t\leq0$.

\begin{figure}[t]
\centering
\includegraphics[width=0.85\textwidth]{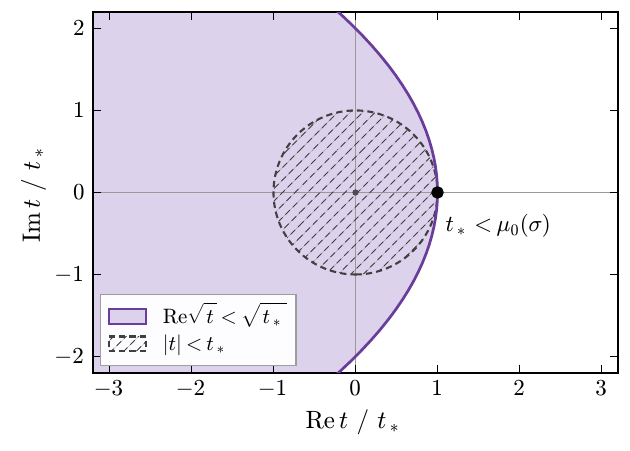}
\caption{The complex $t$-plane at fixed ${\rm Re}\,p=\sigma>J(0)$, in units of $t_\ast$, where  $t_\ast<\mu_0(\sigma)$ is a real point. We show that if  the left-hand side of \eq{null-smooth} converges at $t=t_\star$ for $p=\sigma$, it implies that the series must also converge in the shaded parabolic region, ${\rm Re}\sqrt{t}<\sqrt{t_\ast}$ shown above. Taking $t_\ast\to\mu_0(\sigma)$ gives the region \eq{parabolaregion}, where $g(p,t)$ must be analytic and cannot contain the $t$-channel poles, $\mu_i(p)$.}
\label{fig:parabolic}
\end{figure}

We use a similar approach to extend this region of convergence
in the complex $t$-plane. For a given $p=\sigma+i\tau$ with
$\sigma>J(0)$, we fix a positive $t=t_\star$ such that the
series converges absolutely. For this it suffices to choose
$J(t_\star)<\sigma$, since using $R_n(t_\star)\geq 0$, we have
\bea
 \sum_{n=1}^\infty\left|\frac{R_n(t_\star)}{(m_n^2)^{p+1}}\right|
 =\sum_{n=1}^\infty\frac{R_n(t_\star)}{(m_n^2)^{\sigma+1}}
 <\infty.
 \label{parabconv}
\eea
By an argument similar to the one used in \eq{rocarg} the series will converge wherever, $|R_n(t)|\leq R_n(t_\star)$, for all sufficiently large $n$. The positivity of the Taylor coefficients of
$R_n(t)$  implies that $|R_n(t)|\leq R_n(|t|)\leq R_n(t_\star)$
for $|t|\leq t_\star$. Thus, the series converges absolutely in 
the region $|t|<t_\star$. This region is shown by the hatched disc in Fig.~\ref{fig:parabolic}.

We can, however, do better by using the fact that $R_n(t)$ is a
positive sum of Legendre polynomials. Let us once again write
$1+2t/m_n^2=\cosh\theta_n$, where $\theta_n$ is now complex.
We now use the fact that, $P_j(\cosh\theta_n)$, can be written as  a sum of exponentials $e^{m\theta_n}$ (see for eg. Ref.~\cite{Caron-Huot:2016icg})
with non-negative coefficients to obtain,
\bea
 \left|P_j(\cosh (\theta_n))\right|
 \leq P_j\left(\cosh(\Re(\theta_n))\right).
\eea
Now, using $t=m_n^2\sinh^2(\theta_n/2)$, we see that
\bea
 m_n^2\cosh(\Re(\theta_n))=|t|+|m_n^2+t|.
\eea
As $P_j(z)$ is non-decreasing for real $z\geq 1$, it follows from
\eq{res2} that
\bea
 |R_n(t)|\leq R_n(t_\star)
 \qquad\text{for}\qquad
 |t|+|m_n^2+t|<m_n^2+2t_\star.
 \label{ellipsebound}
\eea
which defines the interior
of an ellipse in the complex $t$-plane.

Notice that for the convergence of the LHS of \eq{null-smooth} we
only need \eq{ellipsebound} to hold for all sufficiently large $n$.
For fixed $t$, as $n\to\infty$,
\bea
 |t|+|m_n^2+t|-m_n^2\ \longrightarrow\
 |t|+\Re(t)=2\left(\Re(\sqrt{t})\right)^2.
\eea
Thus any $t$ satisfying $\Re(\sqrt{t})<\sqrt{t_\star}$ lies inside
the ellipse for all sufficiently large $n$. Here and in what follows
we choose the square root with non-negative real part. Since the
inequality is strict \eq{ellipsebound} holds in a small neighbourhood
of $t$ for all sufficiently large $n$.

We therefore conclude that if our general Dirichlet series
converges absolutely at a positive value $t=t_\star$, it
converges absolutely and locally uniformly in the whole region
$\Re(\sqrt{t})<\sqrt{t_\star}$. In order to make this region
as large as possible, we notice that, as $J(t)$ and $\mu_0(p)$
are mutual inverses, we can take $t_\star$ arbitrarily close
to $\mu_0(\sigma)$ from below while still satisfying
$J(t_\star)<\sigma$. We thus conclude that $g(p,t)$ is analytic
in $t$ in the region
\bea
 \Re(\sqrt{t})<\sqrt{\mu_0(\Re(p))}.
 \label{parabolaregion}
\eea
As shown in Fig.~\ref{fig:parabolic}, the boundary of this
region is a parabola with its focus at $t=0$ and vertex at
the first $t$-channel pole for real $p=\sigma$.

The fact that $g(p,t)$ must be analytic in the region given by
\eq{parabolaregion} implies that, for any $p$ with
$\Re(p)>J(0)$, the functions $\mu_i(p)$ cannot take values
inside the corresponding parabola. Indeed, if for some such
$p$ we have $\mu_i(p)=t_0$, where $t_0$ is a complex
number inside the parabola, this would give rise to a pole
of $g(p,t)$ at $t=t_0$, contradicting its analyticity
in this region.\footnote{One might wonder whether the poles
arising from two different terms, $r_i(p)/(\mu_i(p)-t)$ and
$r_j(p)/(\mu_j(p)-t)$, could cancel each other. Notice,
however, that if $\mu_i(p)$ lies strictly inside the parabola
for a given $p$, it must, by continuity, remain inside the
corresponding parabola for nearby values of $p$. For the
cancellation to persist, we would thus require
$\mu_i(p)=\mu_j(p)$ in an open neighbourhood of this point.
By the identity theorem, the two trajectories would then
coincide identically  if analytically  continued
along a common path. This would contradict their identification with
distinct poles at integer values of $p$ in \eq{nullc}.
Similarly, requiring $r_i(p)=0$ throughout this neighbourhood
would imply that $r_i(p)$ vanishes identically, again
contradicting \eq{nullc}. }

Requiring that the $\mu_i(p)$ lie outside or on the boundary
of the parabola, we obtain
\bea
 \Re\sqrt{\mu_i(p)}\geq\sqrt{\mu_0(\Re(p))},
 \label{parabolicbound}
\eea
for $\Re(p)>J(0)$. In particular  for the leading spin states we have,
\bea
 \Re M_0(\sigma+i\tau)\geq M_0(\sigma).
 \label{leadingparabolicbound}
\eea

Let us now come to the $stu$-symmetric case and  consider the continuation
from even integer values of $p$ in \eq{even}. Notice that
for sufficiently large $n$ the only change in the summand
is an additional factor
$1+(1+t/m_n^2)^{-p-1}$, which tends to $2$ uniformly as $n \to \infty$. The above
convergence argument therefore goes through unchanged.
The only subtlety here is that, for fixed $n_0$, we can
establish analyticity only in the part of the region in
\eq{parabolaregion} where $\Re(t)>-m^2_{n_0}$.
However, as discussed in App.~\ref{carlson}, $n_0$
can be made arbitrarily large without affecting the
positions of the $t$-channel poles. Thus, the whole region
in \eq{parabolaregion} is forbidden for the $\mu_i(p)$,
and we recover the bound in \eq{parabolicbound}.


This requirement in \eq{parabolicbound} puts highly restrictive constraints on the $\mu_i(p)$. The precise nature of these constraints depend on the analytic properties of  the $\mu_i(p)$.  As discussed in App.~\ref{carlson} the analyticity of $g(p,t)$ in  the region, $\Re(p) > J(0)$, implies that the $\mu_i(p)$ are analytic functions in this region apart from possible branch points at points where they collide with other trajectories, for eg. $\mu_i(p)= \mu_j(p)$. In particular, they cannot have poles or essential singularities in the region.  Given that $g(p,t)$ is single-valued in this  region the simplest possibility is that the $\mu_i(p)$ are analytic single-valued function with no branch points for $\Re(p)> J(0)$.  The more  general case, however,  is when a set of $\mu_i(p)$  share branch points at point of collision; the set of $\mu_i(p)$ can  then be thought of as a single multi-sheeted  trajectory.  Here we focus on the simpler case where the $\mu_i(p)$  are single-valued and discuss   bounds on the more exotic possibility of multi-sheeted trajectories in our upcoming work~\cite{longer}.

\subsection{Nevanlinna--Pick bounds on the mass spectrum}

We now discuss the bounds on the $\mu_i(p)$ from \eq{parabolicbound} assuming   that they are single-valued analytic functions in the half plane, $\Re(p) >J(0)$.  Consider any real $q>J(0)$. As the leading mass trajectory, $M_0(\sigma)$, is
strictly increasing with real $\sigma$, we have
\bea
 \Re\sqrt{\mu_i(p)}\geq M_0(\Re p)>M_0(q)
 \qquad\text{for}\qquad \Re p>q.
\eea
Thus $f_{i,q}(z)=\sqrt{\mu_i(z+q)}-M_0(q)$  is an analytic  function that maps the right half
plane to itself.  This is a very special class of functions whose values   at different points are related to
each other. Consider $n$ distinct points $z_a$ and $n$ values $w_a$
in the right half plane. The Nevanlinna--Pick interpolation
theorem~\cite{Pick1915Interpolation,Nevanlinna1919} tells us that
an analytic function $f$ mapping the right half plane to itself with
$f(z_a)=w_a$ exists if and only if the Pick matrix
\bea
 \mathcal{P}_{ab}=\frac{w_a+w_b^*}{z_a+z_b^*},
 \qquad a,b=1,\ldots,n,
 \label{eq:np-interpolation}
\eea
is positive semidefinite.\footnote{For a discussion of the theorem
see Ref.~\cite{AglerMcCarthy2015}. The form of the matrix for the
right half plane can be found in Ref.~\cite{ElliottJury2012}.}

Applying the same theorem to $f_{i,q}(z)$ gives,
\begin{equation}
 \mathcal{P}^{(i,q)}=
 \left[\frac{M_{i,a}+M_{i,b}-2M_0(q)}{p_a+p_b-2q}\right]_{a,b=1}^n
 \succeq 0,\qquad J(0)<q<\min_a p_a.
 \label{eq:np-shifted}
\end{equation}
where  $M_{i,a}= \sqrt{\mu_i(p_a)}$, and $p_a$ is  an integer. Notice that we always subtract the leading mass at $q$,
even if the particles of spins $p_a$ lie on a subleading trajectory.
In particular, we can take $q$ to be a physical spin at which the
leading mass is known and apply \eq{eq:np-shifted} to the higher spins.

It is interesting to note that the  concavity bound can also be derived from \eq{eq:np-shifted}. To see
this, consider two spins $p_2>p_1>q$  on the leading trajectory $M_0(p)$. Defining $x_a=p_a-q$ and
$\Delta_a=M_0(p_a)-M_0(q)$, the requirement that the
determinant of the $2\times 2$ Pick matrix be non-negative
gives
\bea
\frac{\Delta_1\Delta_2}{x_1x_2}
\geq
\left(\frac{\Delta_1+\Delta_2}{x_1+x_2}\right)^2
\quad\Longleftrightarrow\quad
\frac{x_1}{x_2}\leq\frac{\Delta_2}{\Delta_1}
\leq\frac{x_2}{x_1}.
\eea
The upper bound thus gives
\bea
\frac{M_0(p_2)-M_0(q)}{p_2-q}
\leq
\frac{M_0(p_1)-M_0(q)}{p_1-q},
\eea
which implies the concavity bound in \eq{concavdis} and \eq{concavdisU}.

\section{Bootstrap meets the  meson spectrum: a numerical analysis}
\label{sec:num}

\input{numerics_section_updated}

\section{Connection to Regge physics}
\label{regge}
 In this section, we give an argument to show that  the abscissa of convergence, $J(t)$, defined in \eq{jt} and \eq{jtu},  is the same function as the leading Regge trajectory  $\alpha(t)$, which controls the asymptotic behavior of the amplitude,
  \begin{equation}\label{reggelimit}
    \begin{aligned}[b]
    \mathcal{A}(s,t)\sim f(t)(-s)^{\alpha(t)}     
    \end{aligned} 
\end{equation}
in the Regge limit, $|s|\gg |t|$. Here the limit must be taken along a direction away from the real line in the complex-$s$ plane~\cite{Caron-Huot:2016icg}. We show the equivalence for the $st$-symmetric case here although it is valid also for the $stu$-symmetric case~\cite{longer}.

To  this end,  we consider the sum over the residue functions up to a given level for which $m_n^2<\mu_\star$,
\bea
      \mathcal{R}(\mu_\star,t)=\sum_{m_n^2<\mu_\star}R_n(t)
\eea
where we chose $\mu_\star$ such that it does not equal the squared mass of any particle. We then compute this quantity for large $\mu_\star$  using our approach as well as using \eq{reggelimit}. 

A well-known result for general Dirichlet series with
positive coefficients, the Wiener--Ikehara Tauberian
theorem~\cite{Ikehara1931,Wiener1932,Korevaar2004},
determines the leading asymptotic behaviour of
$\mathcal{R}(\mu_\star,t)$ for large $\mu_\star$ in terms
of the abscissa of convergence and the residue of the
simple pole at $p=J(t)$. In our case it implies, 
\bea
{\cal R}(\mu_\star,t)&=&\frac{r_{0}(J(t))}{\mu_{0}'(j)|_{j\to J(t)}}\frac{\mu_\star^{J(t)+1}}{J(t)+1}\left(1 +\epsilon(\mu_\star,t) \right),
\label{whara}
\eea
where $\epsilon(\mu_\star,t)\to0$ as $\mu_\star\to\infty$.
Here we use $R_n(t)>0$ for $t>0$ and assume that $J(t)>-1$
and that the simple pole at $p=J(t)$ is the only singularity
of $g(p,t)$ on the line $\Re(p)=J(t)$.

We can also compute ${\cal R}(\mu_\star)$  by performing the  following integral on a counterclockwise circular contour of   radius $\mu_\star$ in the complex-$s$ plane, 
\begin{equation}
    \begin{aligned}[b]
      \frac{1}{2\pi i}\oint_{\vert{}s\vert{}=\mu_\star} A(s,t)\ ds= -\sum_{m_n^2 < \mu_\star} R_n(t).
    \end{aligned} 
    \label{sumresn}
\end{equation}
Performing the same integral explicitly using \eq{reggelimit} we obtain (see for instance Ref.~\cite{Cheung:2025tbr}), 
\begin{equation}
    \begin{aligned}[b]
      \mathcal{R}(\mu_\star,t)=-\frac{1}{2\pi i}\oint_{\vert{}s\vert{}=\mu_\star} A(s,t)\ ds= -\frac{1}{\pi} f(t)\, \, \sin\bigl(\pi \alpha(t)\bigr)\frac{\mu_\star^{\alpha(t)+1}}{\alpha(t)+1},
    \end{aligned} 
    \label{sumres}
\end{equation}
The zeroes of  $\sin (\pi \alpha(t))$ at positive integer values of $\alpha(t)$ are canceled by the $t$-channel  poles in $f(t)$. Comparing the $t$-dependence of \eq{sumres}  and \eq{whara} it is clear  that we must have $J(t)=\alpha(t)$, i.e. the abscissa of convergence of the general Dirichlet series is, in fact, the leading Regge trajectory.

\paragraph{\textit{Note added:}}

As this work was in its final stages, two related preprints appeared that also derived the concavity bound on the masses of the leading spin states. We had independently derived this bound before either preprint was posted. Our results were, however, announced for the first time  on December 18, 2026 at the  DAE-BRNS High Energy Physics symposium held at the Indian Institute of Technology, Hyderabad (see~\cite{Gupta:DAE2026}).  Ref.~\cite{Berman:2026jkx} derives the same bound for planar amplitudes, using dispersion relations in the limit of infinitely many subtractions. Ref.~\cite{Huang:2026dst} studies photon and graviton scattering and finds an analogous concavity of the even-spin threshold masses in the opposite-helicity channel. Our formulation of channel duality through Dirichlet series gives this bound for scalar amplitudes, both for planar amplitudes and for the even-spin spectrum of fully crossing-symmetric ones. In addition, assuming that the trajectories are single-valued analytic functions, we derive shifted Nevanlinna--Pick inequalities that constrain the leading and daughter spectra together. For the light mesons, these give much stronger upper and lower bounds on the leading-trajectory masses than the concavity bound alone, the constraint used in Ref.~\cite{Berman:2026jkx}.


\section*{Acknowledgments}

The authors thank Abhijit Gadde, Shraiyance Jain, Shiraz
Minwalla and Alexander Zhiboedov, all of whose insights
shaped this project in important ways. In an earlier
version of this work, the sum over mass levels was
converted into a Laplace integral. RSG would  
like to thank A. Zhiboedov for drawing his attention to
the possible errors associated with this procedure. This eventually
led the authors to recognise the sum as a general
Dirichlet series. The authors acknowledge support from the Department of Atomic Energy (DAE), Government of India, under Project Identification Number RTI 4012.  A.B. was supported by the Department of Atomic Energy, Government of India, during the initial
stage of this project. 

\section*{Use of AI}
Most of the physics ideas underlying this work were developed
by the authors  with minimal assistance from AI beyond explanations of standard mathematical concepts.
These include deriving the duality constraints, utilizing the properties of the general Dirichlet
series, the connection between its divergence and the appearance
of crossed-channel poles, the interpretation of its abscissa
of convergence as the leading Regge trajectory, using unitarity to obtain the concavity bound and using the fact---that the $\mu_i(p)$ cannot move into the region where the general Dirichlet series converges---to constrain the $\mu_i(p)$.

Over the past few months, however, generative AI tools  have helped us sharpen
some of our mathematical results and  allowed us to draw stronger mathematical consequences within the framework we have developed. Our original
proof of the convexity of $J(t)$ in \eq{convexity} relied on
the Wiener--Ikehara theorem. OpenAI's GPT-6 Astra provided the
more generally applicable proof presented here. Similarly,
while we had already made use of the fact that the trajectories
$\mu_i(p)$ must avoid the negative real axis to obtain the Nevanlinna–Pick bounds, it was Anthropic's
Claude Opus 5.5 that derived the larger, parabolic region of
convergence shown in Fig.~\ref{fig:parabolic}. We also used OpenAI's GPT-6.3 Astra, Anthropic's Claude
Opus 5.5 and Google's Gemini 3.1 Pro to assist with the
numerical analysis in Sec.~\ref{sec:num}, with drafting,
refining and proofreading the manuscript, and with the
preparation of figures.

\appendix

\section{Full derivation of the duality constraint for the \texorpdfstring{$stu$}{stu}-symmetric case}
\label{stu}

We derive \eq{null-cu} from the thrice-subtracted dispersion relation in \eq{Astu}.
For integer $p\geq 3$ and fixed $t\leq 0$ away from the poles at $t=-m_n^2$,
the LHS of \eq{dualityu} is
\begin{equation}
    \left.\frac{1}{p!}\frac{\partial^p A(s,t)}{\partial s^p}\right|_{s=0}
    =\sum_{n=1}^\infty R_n(t)\left[
    \frac{1}{(m_n^2)^{p+1}}+\frac{(-1)^p}{(m_n^2+t)^{p+1}}\right].
    \label{stu-ncu}
\end{equation}
To express the second term as a general Dirichlet series plus a finite sum,
we choose any positive integer $n_0$ such that $m_{n_0}^2+t>0$
and separate the first $n_0-1$ terms of the second sum. We then have
\begin{equation}
    m_n^2+t>0 \qquad \text{for } n\geq n_0.
\end{equation}
For $n<n_0$, $m_n^2+t$ can be of either sign.
At $s=m_n^2$, $t\leftrightarrow u$ symmetry and $s+t+u=0$ imply
\begin{equation}
    R_n(t)=\sum_{j=0}^{j_n}r_{n,j}t^j
    =R_n(-m_n^2-t)=\sum_{j=0}^{j_n}r_{n,j}(-m_n^2-t)^j,
\end{equation}
where $r_{n,j}$ is defined in \eq{stu-coefficients} and vanishes for
$j>j_n$. Although only even spins contribute to \eq{res2}, the power $j$ of $t$
need not be even. Thus \eq{stu-ncu} becomes
\begin{equation}
    \begin{aligned}
    \left.\frac{1}{p!}\frac{\partial^p A(s,t)}{\partial s^p}\right|_{s=0}
    &=\sum_{n=1}^\infty\frac{R_n(t)}{(m_n^2)^{p+1}}
      +(-1)^p\sum_{n=n_0}^\infty\frac{R_n(t)}{(m_n^2+t)^{p+1}}\\
    &\quad+(-1)^p\sum_{n=1}^{n_0-1}\sum_{j=0}^{j_n}r_{n,j}
      \frac{(-m_n^2-t)^j}{(m_n^2+t)^{p+1}}.
    \end{aligned}
    \label{stu-lhsduality}
\end{equation}

To evaluate the RHS of \eq{dualityu}, we interchange $s$ and $t$ in
\eq{Astu} and use
\begin{equation}
    -\frac{t^3}{(m_n^2+s)^3(m_n^2+s+t)}
    =\frac{1}{m_n^2+s+t}-\sum_{k=0}^{2}\frac{(-t)^k}{(m_n^2+s)^{k+1}}.
\end{equation}
Under the convergence condition stated below, Leibniz's rule gives
\begin{equation}
    \begin{aligned}
    &\left.\frac{1}{p!}\frac{\partial^p A(t,s)}{\partial s^p}\right|_{s=0}
    =\sum_{a=0}^{2}B_{a,p}t^a
      +\sum_{n=n_p}^\infty r_{n,p}\left(
        \frac{1}{m_n^2-t}-\sum_{k=0}^{2}\frac{t^k}{(m_n^2)^{k+1}}
      \right)\\
    &\quad+\sum_{n=1}^\infty\sum_{j=0}^p(-1)^{p-j}r_{n,j}
      \left[\frac{1}{(m_n^2+t)^{p-j+1}}
      -\sum_{k=0}^{2}\binom{p-j+k}{k}
        \frac{(-t)^k}{(m_n^2)^{p-j+k+1}}\right].
    \end{aligned}
    \label{stu-rhsduality}
\end{equation}
Here $n_p$ is the lowest level for which $r_{n,p}\neq 0$. By \eq{res2}
and the positivity of the Taylor coefficients, this is the first level
with $j_n\geq p$. Since $j_n$ is even, for $k\geq 1$ we have
\begin{equation}
    n_{2k-1}=n_{2k},\qquad
    r_{n,2k-1}=r_{n,2k}=0\quad\text{for } n<n_{2k}.
\end{equation}

For $n<n_0$, the terms with $j\leq p$ in the last sum of \eq{stu-lhsduality}
cancel against the contribution from the first fraction in square brackets
in \eq{stu-rhsduality}. Moving the remaining terms with $j>p$ to the RHS, we obtain
\begin{equation}
    \begin{aligned}
    &\sum_{n=1}^\infty\frac{R_n(t)}{(m_n^2)^{p+1}}
    +(-1)^p\sum_{n=n_0}^\infty\frac{R_n(t)}{(m_n^2+t)^{p+1}}\\
    &\qquad=\sum_{a=0}^{2}B_{a,p}t^a
      +\sum_{n=n_p}^\infty r_{n,p}\left(
        \frac{1}{m_n^2-t}-\sum_{k=0}^{2}\frac{t^k}{(m_n^2)^{k+1}}
      \right)+\delta_p(t),
    \end{aligned}
    \label{stu-nullcu}
\end{equation}
where
\begin{equation}
    \begin{aligned}
    \delta_p(t)={}&\sum_{n=1}^{n_0-1}\sum_{j=p+1}^{j_n}
       r_{n,j}(-m_n^2-t)^{j-p-1}\\
    &-\sum_{n=1}^{n_0-1}\sum_{j=0}^p(-1)^{p-j}r_{n,j}
      \sum_{k=0}^{2}\binom{p-j+k}{k}
        \frac{(-t)^k}{(m_n^2)^{p-j+k+1}}\\
    &+\sum_{n=n_0}^\infty\sum_{j=0}^p(-1)^{p-j}r_{n,j}
      \left[\frac{1}{(m_n^2+t)^{p-j+1}}
      -\sum_{k=0}^{2}\binom{p-j+k}{k}
        \frac{(-t)^k}{(m_n^2)^{p-j+k+1}}\right].
    \end{aligned}
    \label{stu-remainder}
\end{equation}
The first sum in \eq{stu-remainder} vanishes if $p\geq j_n$ for every
$n<n_0$. 
It can be shown that all the summations converge for $J(0)<3$. The term above is analytic in the half plane, $\Re(t)>-m^2_{n_0}$. Note that $n_0$ and thus $m^2_{n_0}$ can be made arbitrarily large thus allowing us to go as far into the left in the complex-$t$ plane as we need to.

\section{Carlson interpolation and the analyticity of \texorpdfstring{$r_i(p)$ and $\mu_i(p)$}{r_i(p) and mu_i(p)}}
\label{carlson}

We first discuss the $st$-symmetric case. For each integer
$p\geq\lceil\alpha\rceil$, the poles on the RHS of \eq{nullc}
occur at the squared masses of the exchanged particles. We would like
to understand how these poles move as we vary $p$ away from the
integers.

\paragraph{Carlson interpolation.}
Let us fix a real $t\leq0$. As shown in \eq{rocarg}, the Dirichlet
series on the LHS of \eq{nullc} converges absolutely for
$\Re(p)>J(0)$ and defines an analytic function $g(p,t)$ there.
We use the following simple form of Carlson's theorem. A function analytic in a neighbourhood
of the closed right half-plane is uniquely determined by its
values at the non-negative integers if it grows at most
exponentially in this half-plane and is bounded on the
imaginary axis.

Choose an integer $N\geq\lceil\alpha\rceil$ with $N>J(0)$
and let $f(z,t)=g(N+z,t)$. For $\Re(z)\geq0$ we have
\begin{equation}
 |f(z,t)|=\left|\sum_{n=1}^\infty
 \frac{R_n(t)}{(m_n^2)^{N+z+1}}\right|
 \leq (m_1^2)^{-\Re(z)}
 \sum_{n=1}^\infty\frac{|R_n(t)|}{(m_n^2)^{N+1}}.
 \label{cond}
\end{equation}
The sum on the RHS is finite and the prefactor is unity on the
imaginary axis. Thus both growth conditions are satisfied.
Since \eq{nullc} gives $f(k,t)=g(N+k,t)$ for every integer
$k\geq0$, Carlson's theorem fixes $g(p,t)$ for $\Re(p)\geq N$
and analytic continuation then fixes it for $\Re(p)>J(0)$.

\paragraph{Continuation in \texorpdfstring{$t$}{t}.}
We now fix a complex $p$ with $\Re(p)>J(0)$. By continuity of
$J(t)$ at $t=0$ from the right, we can choose $\epsilon>0$
such that $J(\epsilon)<\Re(p)$. For
$|t|<\epsilon$ we have $|R_n(t)|\leq R_n(\epsilon)$.
The series therefore converges absolutely and locally uniformly
near $(p,0)$, so $g(p,t)$ is analytic in both variables there.

For integers $p\geq\lceil\alpha\rceil$, \eq{nullc} already
gives a meromorphic continuation to the whole complex $t$-plane.
We assume that this property persists away from the integers:

\paragraph{(IV) Meromorphicity in \texorpdfstring{$t$}{t}.}
For every fixed complex $p$ with $\Re(p)>J(0)$, we assume that
$g(p,t)$ admits a meromorphic continuation to the whole complex
$t$-plane. Motivated by the form of $g(p,t)$ at integer values
$p=N\geq\lceil\alpha\rceil$ in \eq{nullc}, we further assume
that the poles in $t$ are simple.

This continuation is unique. Indeed, Carlson's theorem has
already fixed $g(p,t)$ for $-\epsilon<t<0$. By the identity
theorem in $t$, these values determine the meromorphic function
everywhere, including the positions and residues of its poles.

As we discuss in Ref.~\cite{longer}, assumption~(IV) is motivated
by maximal analyticity of the second kind in Regge
theory~\cite{Collins:1971Regge}. Khuri~\cite{Khuri:1963Regge}
studied the connection between $p$ and complex angular momentum.
Freedman and Wang~\cite{Freedman:1967Regge} made a very similar
assumption, except that they also allowed for multi-particle cuts. The above assumption, including the assumption that the poles are simple, may be stronger than what is strictly required for our bounds. It does, however, provide a compact way to promote
the $t$-channel poles at integer values of $p$ to
trajectories, $m_n^2\to\mu_i(p)$.

For simple poles the Mittag--Leffler theorem gives the form
used in \eq{null-smooth},
\begin{equation}
 g(p,t)=H(p,t)+\sum_i r_i(p)
 \left[
 \frac{1}{\mu_i(p)-t}
 -\sum_{k=0}^{K_i}\frac{t^k}{\mu_i(p)^{k+1}}
 \right],
 \label{interp}
\end{equation}
where $H(p,t)$ is entire in $t$ and the $K_i$ are chosen to
ensure local uniform convergence away from the poles. At integers
$N\geq\lceil\alpha\rceil$, comparison with \eq{nullc} gives
$\mu_i(N)=m_n^2$ and $r_i(N)=r_{n,N}$ for the contributing
levels. We can then choose $K_i=1$ for all $i$, with
\begin{equation}
 H(N,t)=B_{0,N}+B_{1,N}t.
 \label{b1b2}
\end{equation}

\paragraph{The \texorpdfstring{$stu$}{stu}-symmetric case.}
For fixed $n_0$ we take the second sum in \eq{even} and
\eq{odd} to start at $n=n_0$. For real
$-m_{n_0}^2<t\leq0$ the argument leading to \eq{cond}
applies with $f(z,t)=g(N+2z,t)$ for $N$ even and
$f(z,t)=\tilde g(N+2z,t)$ for $N$ odd. In either case,
\eq{null-cu} gives $f(k,t)$ for every integer $k\geq0$
once $N$ is sufficiently large.

For each fixed $p$ with $\Re(p)>J(0)$, we assume that both
functions are meromorphic in $t$ for $\Re(t)>-m_{n_0}^2$
and have only simple poles, as is again motivated by the
form of \eq{null-cu} at integer values of $p$. As discussed in App.~\ref{stu}, $n_0$ can be made arbitrarily
large. Varying $n_0$ changes only the analytic part of each
function, since the finitely many terms we add or subtract are
analytic in the common domain. The positions and residues of
the $t$-channel poles are therefore unchanged.

\paragraph{How the poles move with \texorpdfstring{$p$}{p}.}
Let $C_i$ be a fixed, positively oriented contour enclosing
just one simple pole $t=\mu_i(p)$ for all $p$ in a small
neighbourhood. The residue theorem gives
\begin{equation}
 \mu_i(p)=
 \frac{\displaystyle\oint_{C_i}t\,g(p,t)\,dt}
      {\displaystyle\oint_{C_i}g(p,t)\,dt},
 \qquad
 r_i(p)=-\frac{1}{2\pi i}\oint_{C_i}g(p,t)\,dt .
\end{equation}
We can choose $C_i$ so that $g(p,t)$ is analytic in $p$ along
the contour.\footnote{Notice that we have already established that
$g(p,t)$ is jointly analytic in a neighbourhood
of $(p_0,0)$ for any $p_0$ with $\Re(p_0)>J(0)$.
It then follows from assumption~(IV) and Rothstein's
lemma~\cite{Kazaryan1986} that $g(p,t)$ is
jointly meromorphic in $p$ and $t$.}  Thus both $\mu_i(p)$ and $r_i(p)$ are locally analytic in $p$.

We now discuss the analytic properties of $r_i(p)$ and $\mu_i(p)$. Consider first this meromorphic function for real negative $t<0$ where it must, in fact, be analytic; this is because  in the region,  $\{t\in \mathbb{R}: t<0\}\times \{p:\Re(p)> \alpha\}$, the  general Dirichlet series converges to yield an analytic function. This implies that within this region, $\mu_i (p)$, cannot take any negative value, say $\mu_(p)=x$, as this will lead to a pole $\sim 1/(\mu_i(p)-t)$, for $t=x$. This, in turn,   disallows $\mu_i(p)$ from having an essential singularity or pole inside the region, $\Re(p)> \alpha$.   This is because $\mu_i(p)$ is guaranteed to take large real negative values in the vicinity of an essential singularity or a  pole.\footnote{ While this fact is known to be true for essential singularities we can show that this holds even in the case of poles. It follows from the open mapping theorem applied to the reciprocal function $1/\mu_i(p)$ near the pole at, $p=z_0$. This theorem requires that the function, $1/\mu_i(p)$, must map an open neigbourhood of $p=z_0$ to an open neighbourhood around the origin, $1/\mu_i(p)=0$, so that $1/\mu_i(p)$ will take negative real values. It follows that $\mu_i(p)$ will take all sufficiently large negative values. Note that this argument assumes that the function is not infinitely sheeted around $z_0$.}

The functions $\mu_i(p)$ can, however, have branch points
even for $\Re(p)>J(0)$. More generally, a finite set of
trajectories $\{\mu_k(p)\}_{k\in M}$ can share branch
points at points of collision. If, upon analytic continuation
around these branch points, the trajectories get permuted
among themselves, the product
\bea
\prod_{k\in M}(t-\mu_k(p))
\eea
is single-valued and, since the trajectories remain bounded
near the collisions, is analytic across these branch points.
While the individual $\mu_i(p)$ are multi-valued, the whole
set is single-valued and monodromy invariant. The whole set of trajectories can, therefore, be thought of as a single multi-sheeted trajectory.  We do not discuss this case further
here as in this work we assume these functions to be
single-valued in this region. We will discuss the multi-sheeted
case in detail in Ref.~\cite{longer}.

\bibliographystyle{JHEP.bst}
\bibliography{references}

\end{document}

%% file: numerics_section_updated.tex
In this section we apply our  analytical bounds   to the observed  QCD meson spectrum.  We present both  postdictions of existing meson masses and predictions of the masses of, yet to be seen, higher spin mesons. While our bounds strictly apply only in the large $N_c$ limit, as Witten persuasively argued in Ref.~\cite{boss}, multiple qualitative features of hadron phenomenology can be explained if we assume that the leading order term in the $1/N_c$ expansion is a good approximation to nature. One of the qualitative features mentioned in Ref.~\cite{boss} is, in fact,  the success of Regge phenomenology.

We now apply these bounds to the mesons exchanged in $\pi\pi$ scattering. At leading order in $1/N_c$~\cite{boss}, the flavour-ordered amplitude is $st$-symmetric and has no $u$-channel poles, so the results of the $st$-symmetric case apply directly. 
Linear fits to the $\rho/f$ trajectory give $J(0)\simeq 0.5$~\cite{Anisovich:2000kxa,Masjuan:2012gc,Albert:2022oes}. Motivated by this, and  following Ref.~\cite{Albert:2022oes}, we therefore assume that this amplitude admits a
once-subtracted dispersion relation, corresponding to
$\alpha=1$ in \eq{pbound}.

We compare three sets of constraints on the leading trajectory, each stronger than the previous one:
\begin{itemize}
  \item[(i)] the sequential spin and mass constraints (SSC and SMC) of Ref.~\cite{Berman:2024owc}: $M_{p+1}>M_p$ and $M_p^2\geq M_{p-1}M_{p+1}$;
  \item[(ii)] the SSC together with concavity, $M_p\leq 2M_{p-1}-M_{p-2}$, so that the \emph{difference} between successive masses cannot increase, see \eq{concavdis};
  \item[(iii)] set (ii) together with the Nevanlinna--Pick conditions at integer and non-integer values of $q$, assuming $J(0)\leq 0.6$, see \eq{eq:np-shifted}.
\end{itemize}
Since a positive concave sequence is log-concave, (ii) implies (i). Set (iii) also contains (ii), because the $2\times2$ minors of the Pick matrices reproduce the concavity bound. It is the only set that uses analyticity in spin and the only one that depends on $J(0)$.  At each spin we find the smallest and largest masses allowed by a given set. For (i) and (ii) this is a linear program. For (iii) the positivity of the Pick matrices makes it a semidefinite program~\cite{Vandenberghe:1996sdp}, which we solve as a sequence of linear programs. Note that the large upper bound on $J(0)$ assumed  here compared to the value in Ref.~\cite{Anisovich:2000kxa,Masjuan:2012gc,Albert:2022oes} gives weaker but still valid constraints

We place the six states from $\rho(770)$ to $f_6(2510)$ on the leading trajectory~\cite{Anisovich:2000kxa,Masjuan:2012gc}. We omit each target mass in turn and let the other five observed masses vary within their experimental $1\sigma$ intervals~\cite{ParticleDataGroup:2024cfk}. In all six cases the allowed range overlaps the measured $1\sigma$ interval (see Fig.~\ref{fig:num-lead} and Table~\ref{tab:meson-leading}). Each set narrows the ranges considerably, for example, the mass range of $f_4(2050)$ falls from $278\,\mathrm{MeV}$ in (i) to $117\,\mathrm{MeV}$ in (ii) and $26\,\mathrm{MeV}$ in (iii), where we find $2.019\,\mathrm{GeV}\leq M_4\leq 2.045\,\mathrm{GeV}$, compared with the measured $(2.018\pm0.011)\,\mathrm{GeV}$.

The Pick conditions also give two qualitatively new results.
First, while sets~(i) and (ii) provide only upper bounds on
the mass of the $\rho(770)$, set~(iii) also provides a
non-trivial lower bound, $M_1\geq 0.488\,\mathrm{GeV}$.
 Second, beyond $J=6$ sets (i) and (ii) allow the trajectory to flatten, and their lower bounds stay at the lower end of the $f_6$ input. The Pick conditions exclude such a flattening. Using all six masses, they raise the lower bound on $M_7$ by $200\,\mathrm{MeV}$, giving $2.620\,\mathrm{GeV}\leq M_7\leq 2.722\,\mathrm{GeV}$.


\begin{table}[!htbp]
  \centering
  \small
  \setlength{\tabcolsep}{5pt}
  \begin{tabular}{@{}clcccc@{}}
    \toprule
    $J$ & State & Measured & (i) SSC $+$ SMC & (ii) SSC $+$ concavity & (iii) Concavity $+$ Pick \\
    \midrule
     1 & $\rho(770)$    & $0.77526(23)$ & $\leq 0.966$     & $\leq 0.865$     & $[0.488, 0.823]$ \\
     2 & $f_2(1270)$    & $1.275(1)$    & $[1.143, 1.425]$ & $[1.231, 1.375]$ & $[1.260, 1.334]$ \\
     3 & $\rho_3(1690)$ & $1.689(2)$    & $[1.599, 1.794]$ & $[1.640, 1.763]$ & $[1.662, 1.698]$ \\
     4 & $f_4(2050)$    & $2.018(11)$   & $[1.967, 2.245]$ & $[1.991, 2.108]$ & $[2.019, 2.045]$ \\
     5 & $\rho_5(2350)$ & $2.330(35)$   & $[2.203, 2.441]$ & $[2.213, 2.371]$ & $[2.240, 2.307]$ \\
     6 & $f_6(2510)$    & $2.470(50)$   & $[2.295, 2.787]$ & $[2.295, 2.704]$ & $[2.488, 2.646]$ \\
    \midrule
     7 & -- & -- & $[2.420, 2.768]$ & $[2.420, 2.745]$ & $[2.620, 2.722]$ \\
     8 & -- & -- & $[2.420, 3.039]$ & $[2.420, 2.970]$ & $[2.706, 2.911]$ \\
     9 & -- & -- & $[2.420, 3.337]$ & $[2.420, 3.195]$ & $[2.758, 3.096]$ \\
    10 & -- & -- & $[2.420, 3.664]$ & $[2.420, 3.420]$ & $[2.789, 3.278]$ \\
    \bottomrule
  \end{tabular}
  \caption{Leading $\rho/f$ masses and bounds in GeV. For the experimentally observed mesons, the mass of the target meson is not taken as an input, while for $J\geq 6$ all six measurements are used. In the second column, the numbers within parentheses denote the $1\sigma$ unceertainty. An entry $\leq U$ means that there is no positive lower bound.}
  \label{tab:meson-leading}
\end{table}

\begin{figure}[!htbp]
  \centering
  \includegraphics[width=0.85\linewidth]{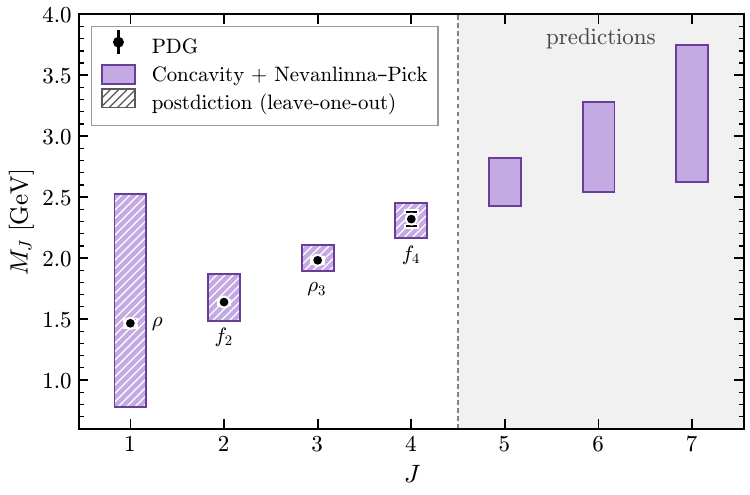}
  \caption{Mass bounds on the first daughter trajectory from set (iii), obtained together with the leading trajectory. For $J\leq4$ the hatched ranges use the other three daughter masses; for $J\geq5$ all four are used. The black points show the measured masses.}
  \label{fig:meson-daughter}
\end{figure}

\begin{samepage}
For the first daughter trajectory, the mass subtracted in the
Pick matrix is the leading mass $M_0(q)$, so the two trajectories
are constrained together. We therefore apply set (iii) to both
simultaneously, retaining all six leading masses as inputs and
omitting each daughter mass in turn. Including the leading
trajectory in the analysis allows us to obtain lower bounds
on the daughter masses. All four measured masses lie within
the resulting ranges (Fig.~\ref{fig:meson-daughter} and
Table~\ref{tab:meson-daughter}).

\par\end{samepage}

\begin{table}[!htbp]
  \centering
  \small
  \begin{tabular}{@{}clcc@{}}
    \toprule
    $J$ & State & Measured & Bounds from (iii) \\
    \midrule
    1 & $\rho(1450)$   & $1.465(25)$ & $[0.775, 2.526]$ \\
    2 & $f_2(1640)$    & $1.639(6)$  & $[1.487, 1.868]$ \\
    3 & $\rho_3(1990)$ & $1.982(14)$ & $[1.894, 2.111]$ \\
    4 & $f_4(2300)$    & $2.320(60)$ & $[2.161, 2.451]$ \\
    \midrule
    5 & -- & -- & $[2.426, 2.825]$ \\
    6 & -- & -- & $[2.538, 3.283]$ \\
    7 & -- & -- & $[2.627, 3.749]$ \\
    \bottomrule
  \end{tabular}
  \caption{First daughter masses and bounds in GeV from set (iii), with all six leading masses as input. Above the line the mass in the same row is omitted; below it all four daughter measurements are used.}
  \label{tab:meson-daughter}
\end{table}